\pdfoutput=1
\documentclass[11pt]{article}
\usepackage{ielabarxiv}
\usepackage[numbers,sort&compress]{natbib}
\usepackage{pgfplots}
\usepackage{twemojis} %
\usetikzlibrary{arrows.meta}
\pgfplotsset{compat=1.18}

\preprintheader{Preprint. Under review.}

\begin{document}
\panelTitle{GainRank: Marginal-Gain Reranking for Deep-Research Agents}
\panelAuthors{Haodong Chen\textsuperscript{1},\quad Shuai Wang\textsuperscript{2},\quad Shengyao Zhuang\textsuperscript{2},\\
Guido Zuccon\textsuperscript{1},\quad Teerapong Leelanupab\textsuperscript{1}}
\panelAffiliation{\textsuperscript{1}The University of Queensland, Brisbane, Australia\\
\textsuperscript{2}Keenable.ai, San Francisco, USA}
\panelEmails{haodong.chen1@student.uq.edu.au, \{g.zuccon, t.leelanupab\}@uq.edu.au\\
\{shuai.wang, shengyao\}@keenable.ai}
\panelLinks{}

\begin{titlepanel}
Deep-research agents need evidence that adds useful information as their searches progress. A relevant document may contribute little beyond previously visited documents, occupying a result slot that could otherwise present missing evidence. We study marginal-gain reranking, which favours candidates that are relevant to the main question but not yet covered by previously visited documents. A proof of concept with online LLM judges shows that reranking by marginal gain reduces agent steps compared with relevance reranking. We introduce GainRank, a compact cross-encoder that scores candidates by their marginal gain given the agent's visit history. It is trained on gain labels derived offline from Qwen3.5-27B judgements of relevance and coverage, without access to gold answers. Across four first-stage retrievers with Tongyi, GainRank improves answer accuracy over no reranking by an average of 7.0 percentage points on InfoSeek-Eval and 8.0 points on BrowseComp-Plus, while reducing agent steps on both benchmarks. On BrowseComp-Plus, the gains extend across eight first-stage retrievers and six agent backbones. Ablations show that both the visit history and marginal-gain supervision contribute to these gains, and analyses show that GainRank ranks unvisited gold documents ahead of visited ones and surfaces them earlier, which helps most under small turn budgets. Code and model will be released.
\end{titlepanel}

\vspace{-1pt}%
\noindent\begin{minipage}{\textwidth}%
\centering
\resizebox{\textwidth}{!}{\definecolor{trainc}{RGB}{196,110,40}%
\definecolor{infc}{RGB}{38,84,140}%
\colorlet{stgray}{black!45}%
\providecommand{\ic}[2]{\raisebox{-.25em}[0pt][0pt]{\twemoji[height=#2]{#1}}}%
\providecommand{\dchip}[1]{\makebox[1.75cm][l]{\ic{page facing up}{.2cm}\; Document #1}}%
\providecommand{\pbar}[4]{\fill[#4] (#1,#2) rectangle ++({#3*.5},.15); \fill[black!15] ({#1+#3*.5},#2) rectangle ({#1+.5},{#2+.15});}%
\providecommand{\sbar}[4]{\fill[#4] (#1,#2) rectangle ++({#3*1.3},.17);}%
\providecommand{\tcell}[5]{\fill[#2] (#1,4.75) rectangle ++(.86,.55);%
  \node[inner sep=0pt] at ({#1+.43},5.12) {\twemoji[height=.23cm]{#3}};%
  \node[font=\fontsize{5.6}{6.5}\selectfont, inner sep=0pt] at ({#1+.43},4.88) {#4};%
  \node[font=\scriptsize, anchor=south, inner sep=1pt] at ({#1+.43},5.3) {#5};}%
\fontfamily{LinuxBiolinumT-TLF}\selectfont%
\renewcommand{\scriptsize}{\fontsize{6}{7}\selectfont}%
\renewcommand{\footnotesize}{\fontsize{7}{8}\selectfont}%
\renewcommand{\small}{\fontsize{8}{10}\selectfont}%
\begin{tikzpicture}[decoration={brace, amplitude=3pt}, font=\scriptsize, >={Stealth[length=4pt]},
  box/.style={draw=#1, fill=white, rounded corners=2pt, line width=.6pt},
  title/.style={font=\small\bfseries, anchor=north west, inner sep=1pt},
  body/.style={font=\scriptsize, anchor=north west, align=left, inner sep=0pt},
  flow/.style={->, line width=.7pt, draw=black!70},
  chip/.style={draw=#1, fill=white, line width=.4pt, rounded corners=1pt, minimum width=2.05cm, minimum height=.25cm, inner sep=0pt, font=\scriptsize},
  tok/.style={draw=#1, fill=#1!12, line width=.4pt, rounded corners=1pt, minimum width=.42cm, minimum height=.3cm, inner sep=0pt, font=\scriptsize\bfseries},
  qbox/.style={text width=3.1cm, draw=trainc!70, fill=trainc!6, rounded corners=1.5pt, font=\scriptsize, anchor=west, align=left, inner sep=1.5pt},
  side/.style 2 args={fill=#1, text=white, font=\footnotesize\bfseries, rounded corners=2pt, rotate=90, minimum width=#2, minimum height=.45cm, inner sep=0pt}]

\fill[trainc!8, rounded corners=4pt] (-0.8,1.79) rectangle (17.8,6.15);
\fill[infc!8, rounded corners=4pt] (-0.8,-1.22) rectangle (17.8,1.43);
\node[side={trainc}{4.12cm}] at (-0.45,3.97) {Offline training};
\node[side={infc}{2.41cm}] at (-0.45,0.105) {Online reranking};

\tcell{0}{white}{red question mark}{Question}{$Q$}
\draw[stgray, rounded corners=2pt, line width=.5pt] (0,4.75) rectangle ++(.86,.55);
\foreach \i/\f/\e/\w/\s in {0/black!4/light bulb/Think/$r_1$, 1/white/magnifying glass tilted left/Search/$q_1$, 2/black!10/bookmark tabs/Results/{}}
  {\tcell{1.12+\i*.86}{\f}{\e}{\w}{\s}}
\draw[stgray, rounded corners=2pt, line width=.5pt] (1.12,4.75) rectangle ++(2.58,.55);
\foreach \i in {1,2} \draw[stgray!50, line width=.3pt] ({1.12+\i*.86},4.75) -- ++(0,.55);
\draw[decorate, black!60] (1.12,5.62) -- (3.7,5.62) node[midway, above=2pt, font=\footnotesize\bfseries, text=black!80] {Step 1};
\foreach \i/\f/\e/\w/\s in {0/black!4/light bulb/Think/$r_2$, 1/white/magnifying glass tilted left/Search/$q_2$, 2/black!10/bookmark tabs/Results/{}, 3/black!4/light bulb/Think/{}, 4/white/eye/Visit/$d_a$, 5/black!10/page facing up/Document/{}}
  {\tcell{3.96+\i*.86}{\f}{\e}{\w}{\s}}
\draw[stgray, rounded corners=2pt, line width=.5pt] (3.96,4.75) rectangle ++(5.16,.55);
\foreach \i in {1,...,5} \draw[stgray!50, line width=.3pt] ({3.96+\i*.86},4.75) -- ++(0,.55);
\draw[decorate, black!60] (3.96,5.62) -- (9.12,5.62) node[midway, above=2pt, font=\footnotesize\bfseries, text=black!80] {Step 2};
\node at (9.41,5.02) {$\cdots$};
\foreach \i/\f/\e/\w/\s in {0/trainc!8/light bulb/Think/$r_t$, 1/white/magnifying glass tilted left/Search/$q_t$, 2/trainc!40/bookmark tabs/Results/{}}
  {\tcell{9.7+\i*.86}{\f}{\e}{\w}{\s}}
\draw[trainc, rounded corners=2pt, line width=.7pt] (9.7,4.75) rectangle ++(2.58,.55);
\draw[trainc, rounded corners=2pt, line width=1.2pt] (11.42,4.75) rectangle ++(.86,.55);
\foreach \i in {1,2} \draw[trainc!50, line width=.3pt] ({9.7+\i*.86},4.75) -- ++(0,.55);
\draw[decorate, trainc] (9.7,5.62) -- (12.28,5.62) node[midway, above=2pt, font=\footnotesize\bfseries\itshape, text=trainc] {Step $t$};
\node at (12.57,5.02) {$\cdots$};
\tcell{12.86}{white}{check mark button}{Answer}{}
\draw[stgray, rounded corners=2pt, line width=.5pt] (12.86,4.75) rectangle ++(.86,.55);
\foreach \a/\b in {.86/1.12, 3.7/3.96, 9.12/9.25, 9.57/9.7, 12.28/12.41, 12.73/12.86} \draw[->, black!55, line width=.4pt] (\a,5.02) -- (\b,5.02);
\draw[black!30, line width=.5pt] (14.0,4.55) -- (14.0,5.75);
\node[inner sep=0pt] at (14.5,5.1) {\twemoji[height=.55cm]{robot}};
\node[anchor=west, align=left, font=\scriptsize, inner sep=0pt] at (14.95,5.1) {{\footnotesize\bfseries Recorded trajectories}\\ Tongyi on InfoSeek,\\ BM25 over Wiki-25\\ 5,638 trajectories\\ 49,355 searches};
\draw[decorate, decoration={brace, mirror, amplitude=3pt}, trainc] (0,4.66) -- (11.42,4.66) node[midway, below=2pt, font=\footnotesize\bfseries\itshape, text=trainc] (sslab) {search state $s_t$};

\draw[box=stgray] (0,1.9) rectangle (3.1,4.0);
\draw[->, trainc, line width=.7pt] (sslab.west) -| (1.55,4.0);
\node[title] at (0.06,3.96) {\ic{clipboard}{.27cm}\; search state $s_t$};
\node[body] at (0.12,3.5) {%
  $Q$\; main question\\[5pt] $r_t$\; pre-search reasoning\\[5pt] $q_t$\; sub-query\\[5pt] $H_t$\; visited documents ($d_a$, \ldots)};
\draw[->, trainc, line width=.7pt] (11.85,4.75) .. controls (11.85,4.15) and (7.3,4.4) .. (6.55,4.02);
\draw[trainc, fill=trainc!4, rounded corners=2pt, line width=.6pt] (3.45,1.9) rectangle (6.9,4.0);
\node[title, text=trainc] at (3.5,3.96) {\ic{magnifying glass tilted right}{.27cm}\; Candidates $d$};
\node[body] at (3.56,3.58) {BM25 top 50 for $q_t$};
\foreach \y/\t in {3.2/1, 2.6/3} \node[chip=stgray] at (5.17,\y) {\dchip{$d_\t$}};
\node[chip=trainc, line width=.9pt] at (5.17,2.9) {\dchip{$d_2$}};
\node at (5.17,2.38) {$\vdots$};
\node[chip=stgray] at (5.17,2.1) {\dchip{$d_{50}$}};
\draw[flow] (6.9,2.95) -- (7.25,2.95);

\draw[box=trainc] (7.25,1.9) rectangle (13.15,4.0);
\node[title] at (7.3,3.96) {Marginal-gain labelling \ic{snowflake}{.27cm}};
\node[body] at (7.36,3.55) {input: $s_t$ and $d$, with visited documents in full text};
\node[font=\scriptsize, text=black!60] at (10.87,3.2) {$P(\texttt{yes})$};
\node[qbox] at (7.31,2.86) {Does $d$ help answer\\ the main question?};
\node[qbox] at (7.31,2.25) {Is all its useful information\\ already in the visited documents?};
\pbar{10.62}{2.785}{.80}{trainc}
\pbar{10.62}{2.175}{.10}{trainc}
\node[font=\scriptsize, anchor=west] at (11.14,2.86) {$p_{\mathrm{rel}}$};
\node[font=\scriptsize, anchor=west] at (11.14,2.25) {$p_{\mathrm{cov}}$};
\draw[black!25, line width=.4pt] (11.72,2.0) -- (11.72,3.32);
\node[font=\scriptsize\bfseries] at (12.44,3.2) {gain $g$};
\node[font=\scriptsize] at (12.44,2.96) {$p_{\mathrm{rel}}(1{-}p_{\mathrm{cov}})$};
\foreach \y/\t/\g in {2.7/1/0.02, 2.1/3/0.10} \node[chip=stgray, minimum width=1.15cm] at (12.44,\y) {$d_\t$:\; $\g$};
\node[chip=trainc, line width=.9pt, minimum width=1.15cm] at (12.44,2.4) {$d_2$:\; $0.72$};

\draw[box=trainc] (13.5,1.9) rectangle (17.6,4.0);
\node[title] at (13.55,3.96) {Reranker training \ic{fire}{.27cm}};
\foreach \x/\t in {14.65/$Q$, 15.1/$r$, 15.55/$q$, 16.0/$H$, 16.45/$d$} \node[tok=trainc] at (\x,3.38) {\t};
\node[font=\scriptsize] at (15.55,3.02) {$H$: titles + post-visit interpretations};
\node[draw=trainc, fill=trainc!18, rounded corners=1.5pt, minimum width=2.9cm, minimum height=.32cm, inner sep=1pt, font=\scriptsize\bfseries] at (15.55,2.66) {Qwen3-Reranker-0.6B};
\node[font=\scriptsize] at (15.55,2.32) {score $f(s_t,d)$};
\node[font=\scriptsize] at (15.55,2.05) {gain supervision: $\mathcal{L}_{\mathrm{point}} + \mathcal{L}_{\mathrm{list}}$};
\draw[flow, draw=trainc] (13.15,2.4) -- (13.5,2.4);

\draw[box=infc] (0,-0.75) rectangle (3.1,1.35);
\node[title] at (0.06,1.31) {\ic{clipboard}{.27cm}\; search state $s_t$};
\node[body] at (0.12,0.85) {%
  $Q$\; main question\\[5pt] $r_t$\; pre-search reasoning\\[5pt] $q_t$\; sub-query\\[5pt] $H_t$\; visited documents ($d_a$, \ldots)};
\draw[box=stgray] (3.45,-0.75) rectangle (6.9,1.35);
\node[title] at (3.5,1.31) {\ic{magnifying glass tilted left}{.27cm}\; Candidates $d$};
\node[body] at (3.56,0.93) {any retriever on $q_t$, top 100};
\foreach \y/\t in {0.55/1, 0.25/2, -0.05/3} \node[chip=stgray] at (5.17,\y) {\dchip{$d_\t$}};
\node at (5.17,-0.27) {$\vdots$};
\node[chip=stgray] at (5.17,-0.55) {\dchip{$d_{100}$}};
\draw[box=infc] (7.25,-0.75) rectangle (13.15,1.35);
\node[title] at (7.3,1.31) {Reranking};
\begin{scope}[yshift=-0.1cm]
\foreach \x/\t in {7.95/$Q$, 8.4/$r$, 8.85/$q$, 9.3/$H$, 9.75/$d$} \node[tok=infc] at (\x,0.78) {\t};
\draw[flow, line width=.5pt] (8.85,0.6) -- (8.85,0.4);
\node[draw=trainc, fill=trainc!18, rounded corners=1.5pt, minimum width=2.4cm, minimum height=.34cm, inner sep=1pt, font=\scriptsize\bfseries] at (8.85,0.2) {GainRank};
\node[font=\scriptsize, align=center] at (8.85,-0.27) {scores each candidate\\ independently};
\draw[flow, line width=.5pt] (10.15,0.2) -- (10.75,0.2);
\node[font=\scriptsize, text=black!60] at (11.95,1.1) {score $f(s_t,d)$};
\foreach \y/\t/\v/\c in {0.72/1/.12/black!35, 0.43/2/.95/infc, 0.14/3/.2/black!20, -0.15/4/.75/infc} {
  \node[font=\scriptsize, anchor=east] at (11.25,\y+.085) {$d_\t$};
  \sbar{11.3}{\y}{\v}{\c}}
\end{scope}
\draw[box=infc] (13.5,-0.75) rectangle (17.6,1.35);
\node[title] at (13.55,1.31) {Top 10 \ic{bar chart}{.27cm}};
\node[font=\scriptsize, anchor=north east, text=black!60] at (17.5,1.27) {sorted by $f(s_t,d)$};
\begin{scope}[yshift=-0.1cm]
\foreach \y/\r/\t/\c/\l in {0.75/1/2/infc/{relevant, uncovered}, 0.48/2/4/infc/{relevant, uncovered}, -0.1/9/3/black!20/{unvisited, covered}, -0.37/10/1/black!35/{visited, covered}} {
  \fill[\c] (13.72,\y-.075) rectangle ++(.15,.15);
  \node[anchor=west, font=\scriptsize] at (13.9,\y) {\makebox[.24cm][r]{\r}\; $d_\t$\; \l};}
\foreach \k in {0,1,2} \fill (14.39,{0.3-\k*0.1}) circle (.012);
\foreach \a/\b in {3.1/3.45, 6.9/7.25, 13.15/13.5} \draw[flow] (\a,0.4) -- (\b,0.4);
\end{scope}

\draw[flow, draw=trainc, line width=1.1pt] (15.55,1.9) -- (15.55,1.61) -| node[pos=.25, fill=white, inner sep=1pt, text=trainc, font=\footnotesize\bfseries] {GainRank} (8.85,1.35);
\draw[flow, dashed, draw=infc] (15.55,-0.75) -- (15.55,-1.02) -| node[pos=.25, fill=infc!8, inner sep=1.5pt, text=infc, font=\scriptsize] {\textbf{The agent visits documents, $H$ is extended, and the next search begins}} (1.55,-0.75);

\pgfresetboundingbox
\path[use as bounding box] (-0.8,-1.22) rectangle (17.8,6.15);
\end{tikzpicture}
}

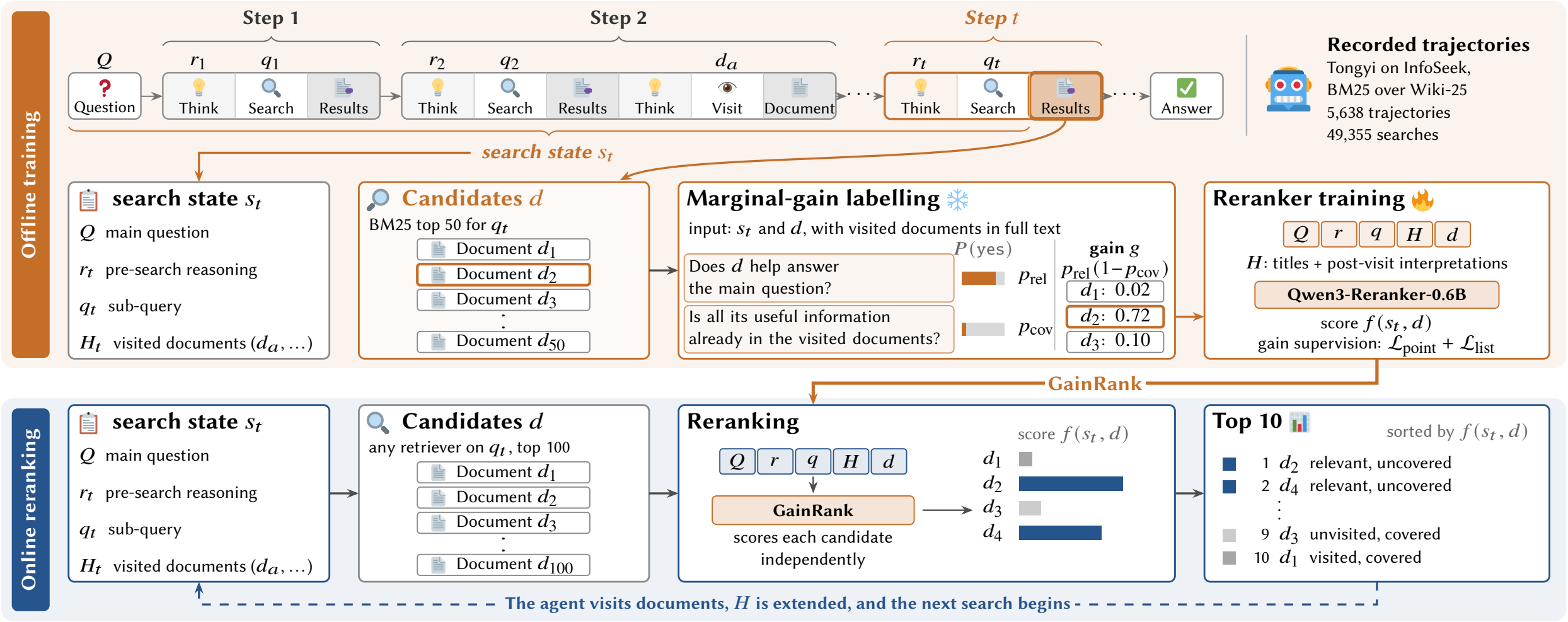
\captionof{figure}{Overview of GainRank training and inference. Top (offline): for each recorded search state $s_t$, BM25 candidates are labelled with relevance $p_{\mathrm{rel}}$ and coverage $p_{\mathrm{cov}}$ by Qwen3.5-27B, and GainRank is trained on the marginal gain $g=p_{\mathrm{rel}}(1-p_{\mathrm{cov}})$. Bottom (online): GainRank scores the first-stage top 100 against the agent's current search state and returns the top 10. Examples are illustrative.}
\label{fig:overview}
\end{minipage}

\section{Introduction}
\label{sec:intro}

Deep-research agents answer complex questions through repeated searches and document visits~\cite{tongyi2025,searchr12025,webthinker2025,drsurvey2025}. At each search step, a reranker can select and order the retrieved candidates shown to the agent, typically in a list of ten documents~\cite{browsecompplus2025}. As evidence accumulates, a document may remain relevant to the question yet add little beyond the documents the agent has already visited. Such documents occupy result slots that could otherwise present missing evidence. Reranking should therefore account for the additional information a candidate provides given the agent's visit history. This can be done without modifying the agent, the first-stage retriever, or the index.

The idea that a document's value depends on the information already available to the searcher has a long history in information retrieval~\cite{goffman1968}. Maximal marginal relevance balances relevance against redundancy with previously selected documents~\cite{mmr1998}, and novelty-aware retrieval and evaluation reward additional information across documents~\cite{zhai2003,clarke2008}. Applying this view to an individual searcher requires a reference for what information that searcher has already encountered. For human searchers, what they have read and understood is often only partially observed, so ranking methods commonly approximate it with the documents ranked above each candidate. Search-agent trajectories provide a more explicit record: they list the documents the agent has visited and the agent's interpretation of each after the visit. A reranker can therefore assess candidates against this visit history, which accumulates across search steps, while the sub-query continues to express the agent's current information need.

Recent work incorporates agent context into retrieval and reranking to improve relevance estimation. AgentIR encodes pre-search reasoning for dense retrieval~\cite{agentir2026}, while ACARe conditions reranking on the main question and pre-search reasoning~\cite{acare2026}. ITER further models marginal gain: it trains a dense retriever on trajectory-derived pairs that treat previously visited relevant documents as redundancy negatives~\cite{iter2027}. We build on this marginal-gain view by deriving explicit candidate-level relevance and coverage judgements and training a cross-encoder that reads the visit history when scoring each candidate.

We define marginal gain through two judgements: whether a candidate is relevant to the main question, and whether it is covered by previously visited documents. A candidate is relevant if it contains facts useful for answering the main question, and covered if all such facts are already contained in previously visited documents. A candidate therefore has high gain when it is relevant but not yet covered. An initial proof of concept shows that online LLM judges reranking candidates by marginal gain reduce agent steps compared with conventional relevance reranking. We introduce GainRank, a compact cross-encoder reranker that scores candidate documents by their estimated marginal gain given the agent's visit history. We use Qwen3.5-27B offline to judge relevance and coverage without access to gold answers, then fine-tune Qwen3-Reranker-0.6B on the resulting gain labels. When reranking search results, GainRank scores each candidate using the main question, the agent's pre-search reasoning, the current sub-query, and the visit history.

Across four first-stage retrievers with Tongyi, GainRank improves official-judge accuracy over no reranking by an average of 7.0 percentage points on InfoSeek-Eval and 8.0 points on BrowseComp-Plus, while reducing agent steps on both benchmarks. Further evaluations on BrowseComp-Plus show that the accuracy gains extend across eight first-stage retrievers and six agent backbones without further fine-tuning. Controlled ablations on BrowseComp-Plus show that adding visit history improves accuracy by 3.9 points, and training on gain rather than relevance labels from the same labelling model improves accuracy by 4.9 points.

Our contributions are:
\begin{itemize}
    \item We derive candidate-level marginal-gain labels for agentic reranking from judgements of relevance to the main question and coverage by the agent's visit history, without access to gold answers.
    \item We train a compact cross-encoder on these labels to score candidates against the agent's visit history, enabling reranking without online LLM judging or changes to the first-stage retriever.
    \item We evaluate on InfoSeek-Eval and BrowseComp-Plus, test transfer across first-stage retrievers and agent backbones, and show through ablations and trajectory analyses that both visit history and marginal-gain supervision are needed, and that GainRank surfaces gold documents earlier, which matters most when the agent has a small turn budget.
\end{itemize}

\section{Related Work}
\label{sec:related}

\textbf{Retrieval for search agents.} Recent work adapts retrieval models to search agents through contextual inputs and supervision derived from agent trajectories. AgentIR encodes pre-search reasoning together with the sub-query~\cite{agentir2026}. ITER additionally includes the main question and earlier sub-queries, and trains with trajectory-derived signals that treat previously visited relevant documents as redundancy negatives~\cite{iter2027}. LRAT learns from browsing actions and post-browse reasoning~\cite{lrat2026}, while Agentic-R combines local relevance with final-answer correctness~\cite{agenticr2026}. Other work changes how agents access the corpus, through shell tools or structured search interfaces~\cite{dci2026,rise2026,sieve2026}. Our work focuses on second-stage reranking, allowing the first-stage retriever and its index to remain unchanged.

\textbf{Rerankers for search agents.} Cross-encoders jointly encode a query and a candidate document~\cite{nogueira2019,monot52020}, while LLM rerankers can order candidate lists through prompting~\cite{rankgpt2023,rankzephyr2023} or score candidates from their internal attention~\cite{selectiveicr2026}. In agentic search, reranking can be performed by the agent's own LLM~\cite{rerankbefore2026} or by a separate ranking model~\cite{meng2026ranking}. RubricRanker trains a listwise selector using search rubrics~\cite{rubricranker2026}. Set-selection methods jointly choose documents for answer generation, accounting for interactions within the selected set~\cite{setr2025,rank4gen2026}. GainRank instead scores each candidate independently against the visit history, without explicitly modelling redundancy among candidates returned in the same search.

ACARe also targets reranking for search agents: it fine-tunes Qwen3-Reranker-4B to score sub-query--candidate pairs using the main question and available pre-search reasoning as additional context~\cite{acare2026}. Its supervision includes oracle rankings generated with access to gold answers and supporting documents. Like ACARe, we build on Qwen3-Reranker's pointwise yes/no scoring design~\cite{qwen3embedding2025}, but include the visit history and train on marginal-gain labels. These labels are derived from relevance and coverage judgements without access to gold answers. ACARe's checkpoint was not publicly available at the time of our experiments, so we examine its context fields through an input ablation (Section~\ref{sec:ablation}).

\textbf{Novelty and redundancy.} A relevant document may add little information beyond what an agent has already visited. Earlier work addresses this in ranking, evaluation, and filtering. Maximal marginal relevance ranks documents by balancing relevance against similarity to previously selected documents~\cite{mmr1998}, and subtopic retrieval favours documents that address subtopics missed by higher-ranked results~\cite{zhai2003}. Novelty-aware evaluation discounts information repeated across ranked documents~\cite{clarke2008}, while novelty detection and temporal summarisation identify sentences or updates that add information beyond earlier content~\cite{soboroff2005,allan2001temporal}. These methods judge novelty against higher-ranked results or earlier content in a stream. In agentic search, novelty can instead be assessed against the documents the agent has visited across successive searches. We use this visit history as the reference for the relevance--novelty formulation in Section~\ref{sec:gain}.

\textbf{LLM-generated supervision for ranking.} LLMs can produce relevance assessments at scale~\cite{thomas2024,umbrela2024}. Whereas these assessments judge each document against the query alone, we use LLM judgements of relevance and coverage to train a compact reranker that estimates a candidate's marginal gain given the agent's visit history.

\section{Methodology}
\label{sec:method}

\subsection{Problem Formulation}
\label{sec:problem}

We consider a search agent that answers a main question $Q$ through iterative search and document visits. At search step $t$, it produces pre-search reasoning $r_t$ and issues a sub-query $q_t$. A first-stage retriever returns a pool $C_t$ of 100 candidate documents. The reranker scores these candidates and returns the top ten, which the agent receives as short snippets. The agent may then visit any of them to read the full text. We define the search state at step $t$ as
\begin{equation}
s_t=(Q,\;r_t,\;q_t,\;H_t),\qquad H_t=\big((v_1,i_1),\dots,(v_n,i_n)\big),
\label{eq:state}
\end{equation}
where the visit history $H_t$ records the documents visited before step $t$, in visiting order. Each entry pairs a visited document $v_j$ with the agent's post-visit interpretation $i_j$, the reasoning it produces immediately after visiting $v_j$. The reranker assigns each candidate $d\in C_t$ a score $f(s_t,d)$.

Conventional relevance rerankers score candidates using only the sub-query $q_t$, while context-aware rerankers such as ACARe also use the main question $Q$ and pre-search reasoning $r_t$~\cite{acare2026}. These rerankers do not explicitly condition on the visit history and therefore do not directly assess whether a candidate's useful information is already covered by previously visited documents. GainRank uses the full search state $s_t$, including $H_t$, to estimate each candidate's additional value at the current step. Previously returned or visited documents are not removed from the candidate pool. We modify neither the first-stage retriever nor the agent.

\subsection{Marginal Gain}
\label{sec:gain}

Following ITER~\cite{iter2027}, we use \emph{marginal gain} to refer to the additional information a document $d$ provides for answering the main question, given the agent's visit history. Earlier work has combined usefulness and novelty: Allan et al.~\cite{allan2001temporal} multiply the two for temporal summarisation, while Zhai et al.~\cite{zhai2003} derive a relevance--novelty product within a risk-minimisation framework for subtopic retrieval. Related formulations, including IA-Select~\cite{agrawal2009}, xQuAD~\cite{santos2010xquad}, and the cascade model underlying expected reciprocal rank~\cite{chapelle2009err}, discount a document's contribution when earlier results have already satisfied the information need. Maximal marginal relevance~\cite{mmr1998} instead subtracts a weighted redundancy term from relevance.

Building on these formulations, we estimate marginal gain from two probabilities, both conditioned on the search state $s_t$. Relevance, $p_{\mathrm{rel}}$, is the probability that a candidate document $d$ contains facts useful for answering the main question. Coverage, $p_{\mathrm{cov}}$, is the probability that all such facts are already contained in the agent's previously visited documents. Formally, marginal gain is the product of relevance and novelty:
\begin{align}
p_{\mathrm{rel}} &= P(\mathrm{relevant}\mid s_t,d), \nonumber\\
p_{\mathrm{cov}} &= P(\mathrm{covered}\mid s_t,d), \nonumber\\
g_t(d) &= p_{\mathrm{rel}}\,(1-p_{\mathrm{cov}}). \label{eq:gain}
\end{align}
Here, $1-p_{\mathrm{cov}}$ represents novelty relative to the agent's previously visited documents. The product acts as a soft conjunction: a candidate receives high gain only when it is likely to be relevant and unlikely to be fully covered.

This formulation distinguishes relevance from the value of additional information. When the visit history is empty, $p_{\mathrm{cov}}=0$, so marginal gain reduces to relevance. Once a document has been visited, its useful facts are already covered; an accurate coverage estimate should therefore be high, giving it low gain even if it remains relevant. An unvisited document whose useful facts are fully covered by the visited documents should likewise receive low gain. A document returned earlier but not visited is not penalised simply for having appeared before; its gain depends on whether the visited documents already cover its useful facts.

We estimate relevance and coverage separately rather than asking an LLM to score marginal gain directly. Each estimate is the normalised probability of the model answering \texttt{yes} (Section~\ref{sec:teacher}), avoiding the need to assign a gain score on an arbitrary numerical scale. This decomposition also makes the labels easier to interpret: a low gain can reflect low relevance, high coverage, or both.

\subsection{Proof of Concept: Online Marginal-Gain Reranking}
\label{sec:poc}

Before training a reranker, we test whether online marginal-gain reranking improves answer accuracy or reduces search effort. We run Tongyi-DeepResearch-30B with BM25 over Wiki-25 on 100 randomly sampled questions from the InfoSeek evaluation split. These questions are a subset of the 300-question InfoSeek-Eval set used to evaluate the trained reranker. The training trajectories described in Section~\ref{sec:data} use the InfoSeek training split and the same corpus; BrowseComp-Plus is reserved for evaluating the trained reranker. At every search step, each reranker reorders the top 100 BM25 candidates and returns the top ten to the agent.

We compare no reranking with five rerankers. Two are relevance rerankers that score candidates against the sub-query alone: Qwen3-Reranker-0.6B and bge-reranker-v2-m3. The other three, Jev~\cite{typesafe2026jev}, gpt-oss-120b~\cite{gptoss2025}, and Qwen3.5-27B~\cite{qwen35}, act as marginal-gain judges. Jev is a closed commercial model that returns probabilities rather than generated text. We include Jev as a reference judge because of its strong zero-shot relevance-ranking performance on BEIR~\cite{zhuang2026beyond}. The two open-weight LLMs provide alternatives from different model families and at different scales.

Each judge receives the main question, pre-search reasoning, sub-query, full text of the previously visited documents in visiting order, and the candidate text. It estimates relevance and coverage separately and combines the resulting probabilities using Equation~\eqref{eq:gain}. Jev returns these probabilities directly; for the two open-weight judges, we use the normalised likelihood of generating \texttt{yes} at the answer position.

\begin{table}[t]
\centering
\caption{Proof of concept comparing online marginal-gain judges with relevance rerankers on 100 InfoSeek evaluation questions (Tongyi-DeepResearch-30B, BM25 top 100 reranked online, top 10 shown). Steps, searches and tokens are averages per question; tokens are the agent's cumulative prompt tokens. Higher is better for correct answers and lower for the rest; bold marks the best value per column. A response is correct if its normalised text contains the normalised reference answer; uncertain cases are reviewed manually.}
\label{tab:poc}
\setlength{\tabcolsep}{3pt}
\begin{tabular}{lcccc}
\toprule
Reranker & Correct & Steps & Searches & Tokens (k) \\
\midrule
No reranking & 74 & 17.9 & 11.4 & 271 \\
\multicolumn{5}{l}{\textit{Relevance rerankers}} \\
\quad Qwen3-Reranker-0.6B & 77 & 17.2 & 10.7 & 253 \\
\quad bge-reranker-v2-m3 & 76 & 17.2 & 11.2 & 261 \\
\multicolumn{5}{l}{\textit{Marginal-gain judges}} \\
\quad Jev & \textbf{78} & 16.9 & 10.8 & 237 \\
\quad gpt-oss-120b & 76 & 15.8 & 10.4 & 197 \\
\quad Qwen3.5-27B & \textbf{78} & \textbf{14.6} & \textbf{8.6} & \textbf{175} \\
\bottomrule
\end{tabular}
\end{table}

Table~\ref{tab:poc} shows that all five rerankers answer 76--78 questions correctly, compared with 74 without reranking, while reducing average agent steps and cumulative prompt tokens. All three marginal-gain judges reduce search effort further, using fewer steps and prompt tokens than either relevance reranker. Qwen3.5-27B achieves the largest reductions: compared with Qwen3-Reranker-0.6B, it uses 2.6 fewer steps, 2.1 fewer searches, and about 30\% fewer agent prompt tokens per question, while answering 78 rather than 77 questions correctly.

Accuracy is similar across rerankers on this sample. Qwen3.5-27B matches Jev's accuracy while using fewer agent steps, and the larger gpt-oss-120b offers no improvement on either measure. We therefore select Qwen3.5-27B as the labelling model. Its open weights also support reproducible labelling and local deployment without an external API. Online judging nevertheless requires about 170{,}000 requests across the 100 questions, with separate relevance and coverage requests for each candidate. To avoid these requests during online search, we use Qwen3.5-27B only offline to label candidates from recorded agent trajectories, and train GainRank, a compact cross-encoder, to replace it as the online reranker.

\subsection{Training Trajectories and Candidates}
\label{sec:data}

We use the BM25 trajectories collected for ITER~\cite{iter2027}, generated by Tongyi-DeepResearch-30B on InfoSeek training questions~\cite{infoseek2025} over Wiki-25. The 5,638 trajectories with correct final answers provide 49,355 search steps. Each step yields a search state comprising the main question, pre-search reasoning, sub-query, and visit history with post-visit interpretations. We take only these states from ITER and do not reuse its behaviour-derived training pairs.

Since the result list shown to the agent contains only ten documents, we re-run each recorded sub-query on BM25 and retain the top 50 without de-duplication, allowing previously returned or visited documents to be labelled alongside other candidates. We label 50 candidates per step to balance coverage of high-gain documents against labelling cost: in the proof of concept, the BM25 top 50 contains 80\% of the Qwen3.5-27B judge's high-gain candidates (those with $g>0.5$), compared with 53\% in the top 20. Together, these lists contain 2,453,791 candidates for labelling. At inference, the trained reranker scores the top 100.

\subsection{Marginal-Gain Labels}
\label{sec:teacher}

The labelling procedure uses the same input format and relevance and coverage questions as the proof of concept (Section~\ref{sec:poc}). Each candidate is assessed in its corresponding search state, so the same document can receive different labels at different search steps.

Relevance and coverage are assessed in separate requests, each with explicit criteria for answering yes or no. If a candidate has already been visited, we prepend a marker to its text identifying the matching document in the visit history. With thinking disabled and temperature set to zero, the labelling model generates one token per request. We apply a softmax over the logits of the \texttt{yes} and \texttt{no} tokens, take the probability assigned to \texttt{yes} as $p_{\mathrm{rel}}$ or $p_{\mathrm{cov}}$, and compute the gain label using Equation~\eqref{eq:gain}.

\begin{table}[t]
\centering
\caption{Distribution of marginal-gain labels by candidate type over the 2,453,791 training candidates. Rows are relative to the current search: candidates the agent visited earlier, candidates shown to the agent in an earlier top ten but not visited, and candidates never shown. Proportion is the fraction of all candidates in each category. Rel. is the percentage with $p_{\mathrm{rel}}>0.5$; Cov.\,$\mid$\,Rel. is the percentage of these relevant candidates with $p_{\mathrm{cov}}>0.5$; high gain is the percentage with $g>0.5$.}
\label{tab:labels}
\setlength{\tabcolsep}{3pt}
\begin{tabular}{lcccc}
\toprule
Candidate & Proportion & Rel. & Cov.\,$\mid$\,Rel. & High gain \\
\midrule
Visited before & 2.0\% & 62.1\% & 99.4\% & 0.2\% \\
Returned, not visited & 30.9\% & 8.5\% & 5.4\% & 6.9\% \\
Never returned & 67.0\% & 5.8\% & 1.7\% & 5.2\% \\
\midrule
All & 100\% & 7.8\% & 18.8\% & 5.6\% \\
\bottomrule
\end{tabular}
\end{table}

To examine whether the labels reflect the definition of marginal gain, we group the training candidates by their status before the current step (Table~\ref{tab:labels}). The labels show three expected patterns. First, visited documents are often relevant but almost always covered: 62.1\% of them are relevant ($p_{\mathrm{rel}}>0.5$), and 99.4\% of these are labelled as covered ($p_{\mathrm{cov}}>0.5$), so they rarely receive high gain. Second, documents returned earlier but not visited are not penalised for having appeared: they are more often relevant than candidates never returned (8.5\% vs.\ 5.8\%) and rarely covered (5.4\%), giving them the highest high-gain rate (6.9\%). Third, for candidates never returned, coverage rarely applies (1.7\%), so their gain largely reduces to relevance. Although high-gain candidates are sparse, 62.5\% of search steps contain at least one, so most candidate lists provide a positive example for the listwise objective (Section~\ref{sec:reranker}).

\subsection{GainRank Training}
\label{sec:reranker}

We fully fine-tune a Qwen3-Reranker-0.6B cross-encoder on these gain labels. Its input combines the main question, pre-search reasoning, sub-query, visit history, and the first 512 tokens of the candidate document. Since visited documents can be long, each history entry keeps only the document's title, together with the agent's post-visit interpretation, rather than its full text. Inputs are capped at 8,192 tokens, with the oldest visit-history entries dropped first when necessary.

The cross-encoder processes each candidate independently and computes its score from the final-position logits $z_{\mathrm{yes}}$ and $z_{\mathrm{no}}$ for the tokens \texttt{yes} and \texttt{no}:
\begin{equation}
f(s_t,d)=z_{\mathrm{yes}}-z_{\mathrm{no}}.
\label{eq:reranker-score}
\end{equation}
Training combines a pointwise loss that fits the gain labels with a listwise loss that compares candidates within the same search step. The pointwise loss is binary cross-entropy between the sigmoid of the score, $\sigma(f(s_t,d))$, and the soft gain label $g_t(d)$, averaged over candidates. For the listwise loss, we convert the gain labels into a target distribution over the labelled candidates $C_t$ of step $t$:
\begin{equation}
p_t(d)=\frac{\exp(g_t(d)/\tau)}{\sum_{d'\in C_t}\exp(g_t(d')/\tau)},
\qquad \tau=0.2,
\label{eq:listwise-target}
\end{equation}
and compute its cross-entropy with the softmax of the model's scores over $C_t$~\cite{listnet2007}, averaged over search steps. Candidates interact only through this comparison and are still encoded independently. The two losses receive equal weight:
\begin{equation}
\mathcal{L}=\mathcal{L}_{\mathrm{point}}+\mathcal{L}_{\mathrm{list}}.
\label{eq:training-loss}
\end{equation}

Training batches contain complete candidate lists from one or more search steps, with approximately 100 candidates per batch. We hold out 2\% of questions for validation and train for one epoch using AdamW with a learning rate of $10^{-5}$. The final checkpoint reaches a validation nDCG@3 of 0.794 against the held-out gain labels and is used in all experiments.

During search, the reranker scores the top 100 first-stage candidates against the current search state and returns the ten highest-scoring documents to the agent (Figure~\ref{fig:overview}).

\section{Experimental Setup}
\label{sec:setup}

\textbf{Benchmarks.} We evaluate on BrowseComp-Plus~\cite{browsecompplus2025}, a fixed-corpus benchmark derived from BrowseComp~\cite{browsecomp2025}, with 830 questions and 100{,}195 web documents. Its document-level annotations mark gold documents, which contain the answer, and evidence documents, which provide supporting information. All configurations use the full question set and the same corpus. Neither the questions nor the corpus is used to train the reranker; training uses InfoSeek trajectories over Wiki-25 (Section~\ref{sec:data}).

We also use InfoSeek-Eval~\cite{infoseek2025} for in-domain evaluation. It contains 300 multi-hop information-seeking questions disjoint from those used to collect the training trajectories. Retrieval uses Wiki-25, a corpus of 11.2 million chunks of up to 512 tokens.

The main comparison uses Tongyi with four first-stage retrievers on both benchmarks. Additional retrievers, agent backbones, and all analyses are evaluated on BrowseComp-Plus.

\textbf{First-stage retrievers.} To assess transfer across retrieval methods, we use BM25~\cite{bm25} for lexical retrieval, SPLADE++~\cite{splade2022} for learned sparse retrieval, ColBERTv2~\cite{colbertv22022} for multi-vector retrieval, and Qwen3-Embedding-0.6B (Qwen3-Emb-0.6B)~\cite{qwen3embedding2025} for dense retrieval. We also include four retrievers trained for agentic search: LRAT-0.6B~\cite{lrat2026}, ITER-0.6B, ITER-4B~\cite{iter2027}, and AgentIR-4B~\cite{agentir2026}. Qwen3-Emb-0.6B is the default unless otherwise stated.

\textbf{Reranking baselines.} We compare GainRank with no reranking and three relevance rerankers that use only the sub-query: Qwen3-Reranker-0.6B (Qwen3-Reranker)~\cite{qwen3embedding2025}, bge-reranker-v2-m3 (BGE)~\cite{flagembedding2023}, and monoT5-3B (monoT5)~\cite{monot52020}; we use these short names in the rest of the paper. All rerankers reorder the first-stage top 100 and return ten documents to the agent; without reranking, the agent receives the original top ten. Qwen3-Reranker is also the pretrained base of GainRank, so comparing with it isolates the effect of our input and training. To separate the effect of the input from that of fine-tuning, we additionally evaluate this base model with our full input and no further training (zero-shot; Table~\ref{tab:ablations}).

\textbf{Agents and search protocol.} We evaluate six agent backbones from three model families. Tongyi-DeepResearch-30B-A3B (Tongyi)~\cite{tongyi2025} serves as the default agent and generated the training trajectories. To assess transfer beyond this agent, we also test gpt-oss-20b and gpt-oss-120b~\cite{gptoss2025}, along with Qwen3.5-4B, 9B, and 27B~\cite{qwen35}. Each run allows up to 100 agent turns, after which the agent must answer.

Agents receive search results as short snippets and can visit a full document using \texttt{get\_document}. For each agent and first-stage retriever pair, the tool interface, decoding settings, and turn budget remain fixed across rerankers. Every agent is allowed up to 100 turns per question, and all runs use seed 42.

\textbf{Evaluation metrics.} We measure answer accuracy on both benchmarks using three LLM judges. Official-judge accuracy uses Qwen3-32B with the BrowseComp grading prompt~\cite{browsecomp2025,browsecompplus2025}; the other judges are Qwen3-30B-A3B-Thinking-2507 and gpt-4o-mini. For each question in BrowseComp-Plus, gold and evidence coverage measure the fractions of annotated gold and evidence documents, respectively, that appear in any top-ten result list during the trajectory. Both metrics are averaged across questions and measure how much of the annotated evidence the search results surface to the agent.

Efficiency is measured by the average number of agent steps and tokens per question. Steps count agent turns, including tool calls and the final answer. Tokens are the agent's cumulative prompt tokens, summed over all LLM calls.

We compare official-judge accuracy using an exact two-sided McNemar test on paired per-question outcomes. All reported $p$-values are adjusted using Holm correction within the comparison families specified in the corresponding table and figure captions.

\section{Main Results}
\label{sec:results}

\subsection{Comparison with Relevance Rerankers}
Table~\ref{tab:reranker-comparison} compares rerankers with Tongyi across four first-stage retrievers on both benchmarks.

\textbf{BrowseComp-Plus.} With the default Qwen3-Emb-0.6B retriever, GainRank achieves the best value on every reported metric. It raises official-judge accuracy from 41.7\% without reranking to 58.8\%, 9.2 points above its pretrained base, Qwen3-Reranker (49.6\%), and 2.5 points above monoT5 (56.3\%), despite having one-fifth of its parameters (0.6B vs.\ 3B). Gold coverage rises from 0.536 to 0.743, and average agent steps fall from 68.9 to 57.7. With GainRank, the general-purpose Qwen3-Emb-0.6B retriever reaches 58.8\% accuracy, comparable to ITER-4B (58.2\%) and AgentIR-4B (57.0\%), two larger retrievers trained for agentic search and used here without reranking. This requires neither retraining the retriever nor rebuilding its index.

Across three agent-oriented first-stage retrievers (ITER-0.6B, ITER-4B, and AgentIR-4B), GainRank improves official-judge accuracy over both no reranking and the pretrained Qwen3-Reranker. Compared with BGE, GainRank achieves higher accuracy with all three retrievers. Compared with monoT5, GainRank achieves slightly higher accuracy with ITER-0.6B but lower accuracy with ITER-4B and AgentIR-4B. Nevertheless, GainRank uses the fewest agent steps and tokens with two of the three retrievers.

\textbf{InfoSeek-Eval.} GainRank compares more favourably with the other rerankers on InfoSeek-Eval than on BrowseComp-Plus. It improves official-judge accuracy over no reranking and the pretrained Qwen3-Reranker with all four first-stage retrievers, and matches or exceeds monoT5 with each of them. It achieves the highest accuracy with Qwen3-Emb-0.6B (79.3\%) and AgentIR-4B (89.3\%), ties with BGE and monoT5 with ITER-4B, and is 0.3 points below BGE with ITER-0.6B. GainRank also uses the fewest agent steps and tokens with every retriever except ITER-4B.

\begin{table*}[tbp]
\centering
\footnotesize
\setlength{\tabcolsep}{2.5pt}
\setlength{\aboverulesep}{0pt}
\setlength{\belowrulesep}{0pt}
\newcommand*{\Tstrut}{\rule{0pt}{\dimexpr\ht\strutbox+0.65ex\relax}}
\newcommand*{\Bstrut}{\rule[-\dimexpr\dp\strutbox+0.4ex\relax]{0pt}{\dimexpr\dp\strutbox+0.4ex\relax}}
\caption{Comparison of rerankers on BrowseComp-Plus (830 questions) and InfoSeek-Eval (300 questions) with Tongyi and four first-stage retrievers. Unindented rows use no reranking; indented rows add the indicated reranker. Off.\ and Think.\ denote the Qwen3-32B and Qwen3-30B-A3B-Thinking-2507 answer judges; Evid.\ is evidence coverage and Tok.\ cumulative prompt tokens in thousands. InfoSeek-Eval has no document annotations, so coverage is not reported for it. Higher is better for accuracy and coverage, and lower for steps and tokens. Bold marks the best value within each first-stage group for each metric. $^\dagger$ marks official-judge accuracy significantly lower than GainRank ($p<0.05$, Holm-corrected for each baseline over the four first stages, within each benchmark).}
\label{tab:reranker-comparison}
\begin{tabular*}{\textwidth}{@{\extracolsep{\fill}}l*{7}{c}|*{5}{c}}
\toprule
\multirow[c]{3}{*}[-4.35pt]{Setting}\Tstrut\Bstrut & \multicolumn{7}{c|}{BrowseComp-Plus (830)} & \multicolumn{5}{c}{InfoSeek-Eval (300)} \\
\cmidrule(lr){2-8}\cmidrule(lr){9-13}
\Tstrut\Bstrut & \multicolumn{3}{c}{Accuracy (\%)} & \multicolumn{2}{c}{Efficiency (Avg.)} & \multicolumn{2}{c|}{Coverage} & \multicolumn{3}{c}{Accuracy (\%)} & \multicolumn{2}{c}{Efficiency (Avg.)} \\
\cmidrule(lr){2-4}\cmidrule(lr){5-6}\cmidrule(lr){7-8}\cmidrule(lr){9-11}\cmidrule(lr){12-13}
\Tstrut\Bstrut & Off. & Think. & 4o-mini & Steps & Tok. (k) & Gold & Evid. & Off. & Think. & 4o-mini & Steps & Tok. (k) \\
\midrule
Qwen3-Emb-0.6B\Tstrut & 41.7$^\dagger$ & 43.0 & 38.8 & 68.9 & 3697 & .536 & .529 & 64.3$^\dagger$ & 65.7 & 57.7 & 44.6 & 1783 \\
\quad + Qwen3-Reranker & 49.6$^\dagger$ & 50.5 & 47.8 & 63.5 & 3335 & .666 & .645 & 77.0 & 77.0 & 67.7 & 30.7 & 1063 \\
\quad + BGE & 52.5$^\dagger$ & 53.7 & 49.8 & 61.1 & 3163 & .669 & .645 & 76.7 & 77.0 & 67.3 & 31.3 & 1128 \\
\quad + monoT5 & 56.3 & 56.9 & 53.4 & 59.9 & 3100 & .708 & .681 & 76.7 & 77.3 & 67.7 & 32.7 & 1175 \\
\quad + GainRank (Ours)\Bstrut & \textbf{58.8} & \textbf{58.6} & \textbf{55.9} & \textbf{57.7} & \textbf{2929} & \textbf{.743} & \textbf{.727} & \textbf{79.3} & \textbf{79.0} & \textbf{70.0} & \textbf{28.6} & \textbf{942} \\
\midrule
ITER-0.6B\Tstrut & 56.4$^\dagger$ & 57.5 & 53.6 & 60.3 & 3134 & .729 & .683 & 79.7$^\dagger$ & 80.7 & 73.3 & 30.0 & 934 \\
\quad + Qwen3-Reranker & 57.5$^\dagger$ & 58.1 & 55.3 & 58.0 & 3009 & .754 & .731 & 82.3 & 83.7 & 75.3 & 26.5 & 795 \\
\quad + BGE & 60.1 & 60.6 & 57.5 & 55.9 & 2832 & .749 & .721 & \textbf{85.0} & 84.3 & 74.0 & 26.0 & 788 \\
\quad + monoT5 & 61.7 & \textbf{63.5} & \textbf{59.2} & 56.5 & 2905 & .795 & .759 & 82.3 & 82.7 & 73.7 & 27.0 & 859 \\
\quad + GainRank (Ours)\Bstrut & \textbf{61.8} & 63.0 & 58.9 & \textbf{55.2} & \textbf{2827} & \textbf{.799} & \textbf{.770} & 84.7 & \textbf{85.3} & \textbf{79.3} & \textbf{24.1} & \textbf{664} \\
\midrule
ITER-4B\Tstrut & 58.2$^\dagger$ & 59.4 & 54.5 & 57.9 & 3027 & .732 & .696 & 86.0 & 86.0 & 78.0 & 25.3 & 794 \\
\quad + Qwen3-Reranker & 58.7$^\dagger$ & 58.9 & 55.4 & 55.8 & 2886 & .787 & .746 & 87.0 & \textbf{88.0} & \textbf{79.7} & 23.0 & \textbf{652} \\
\quad + BGE & 61.0 & 60.8 & 58.3 & 54.5 & 2783 & .793 & .750 & \textbf{87.7} & 87.0 & 76.3 & \textbf{22.2} & 659 \\
\quad + monoT5 & \textbf{64.3} & \textbf{65.1} & \textbf{60.8} & \textbf{53.1} & \textbf{2691} & .819 & .785 & \textbf{87.7} & 87.7 & 79.0 & 23.1 & 714 \\
\quad + GainRank (Ours)\Bstrut & 62.7 & 62.5 & 60.2 & 54.6 & 2787 & \textbf{.836} & \textbf{.796} & \textbf{87.7} & 86.3 & 78.3 & 23.2 & 719 \\
\midrule
AgentIR-4B\Tstrut & 57.0$^\dagger$ & 57.7 & 53.9 & 57.2 & 2966 & .780 & .750 & 83.0$^\dagger$ & 82.3 & 73.0 & 23.4 & 751 \\
\quad + Qwen3-Reranker & 59.6 & 59.8 & 57.0 & 56.9 & 2918 & .778 & .754 & 85.3 & 86.0 & 78.3 & 23.6 & 741 \\
\quad + BGE & 60.5 & 61.1 & 57.2 & 54.7 & 2790 & .768 & .747 & 85.7 & 85.7 & 77.0 & 23.0 & 745 \\
\quad + monoT5 & \textbf{63.1} & \textbf{64.6} & \textbf{60.6} & 54.2 & 2752 & .816 & .780 & 85.3 & 84.7 & 75.7 & 23.2 & 747 \\
\quad + GainRank (Ours)\Bstrut & 61.9 & 63.1 & 59.5 & \textbf{52.8} & \textbf{2681} & \textbf{.841} & \textbf{.809} & \textbf{89.3} & \textbf{90.0} & \textbf{79.0} & \textbf{22.1} & \textbf{671} \\
\bottomrule
\end{tabular*}
\end{table*}

\subsection{Generalization across Retrievers and Agents}
\begin{figure*}[tbp]
\centering
\input{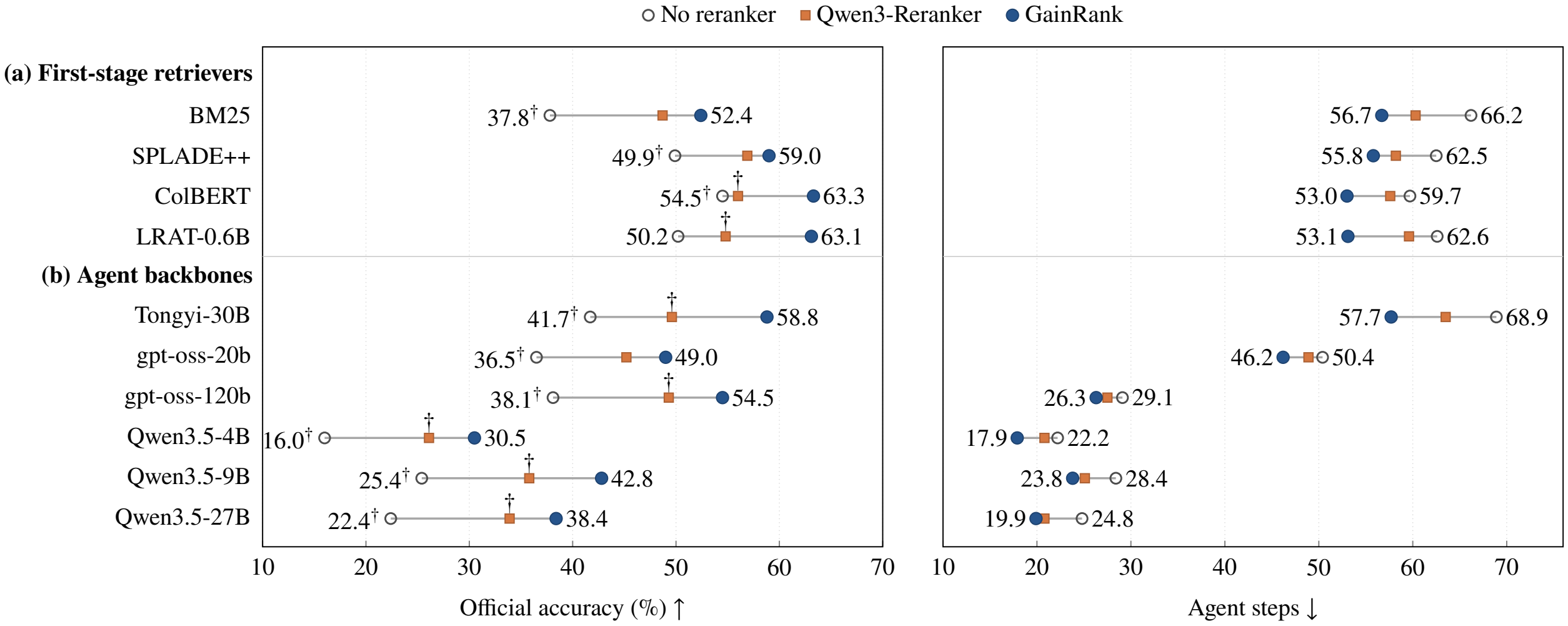}
\definecolor{dotqwen}{RGB}{214,120,64}
\definecolor{dotours}{RGB}{38,84,140}
\pgfplotsset{dotpanel/.style={scale only axis, height=5.8cm,
  axis lines=box, ytick style={draw=none}, xtick pos=bottom, xmajorgrids, grid style={gray!30, line width=.3pt, densely dotted},
  major tick length=2pt, tick style={line width=.4pt}, axis line style={line width=.4pt},
  tick label style={font=\scriptsize}, label style={font=\scriptsize}, clip=false}}
\resizebox{\textwidth}{!}{%
\begin{tikzpicture}
\begin{axis}[dotpanel, name=acc, width=7.2cm, xmin=10, xmax=70, xtick={10,20,30,40,50,60,70}, xlabel={Official accuracy (\%) $\uparrow$}, ymin=-12.7, ymax=-0.3, ytick={-2,-3,-4,-5,-7,-8,-9,-10,-11,-12}, yticklabels={BM25,SPLADE++,ColBERT,LRAT-0.6B,Tongyi-30B,gpt-oss-20b,gpt-oss-120b,Qwen3.5-4B,Qwen3.5-9B,Qwen3.5-27B}]
\draw[gray!45, line width=.3pt] (axis cs:10,-5.5) -- (axis cs:70,-5.5);
\draw[black!35, line width=.7pt] (axis cs:37.8,-2) -- (axis cs:52.4,-2);
\draw[black!35, line width=.7pt] (axis cs:49.9,-3) -- (axis cs:59.0,-3);
\draw[black!35, line width=.7pt] (axis cs:54.5,-4) -- (axis cs:63.3,-4);
\draw[black!35, line width=.7pt] (axis cs:50.2,-5) -- (axis cs:63.1,-5);
\draw[black!35, line width=.7pt] (axis cs:41.7,-7) -- (axis cs:58.8,-7);
\draw[black!35, line width=.7pt] (axis cs:36.5,-8) -- (axis cs:49.0,-8);
\draw[black!35, line width=.7pt] (axis cs:38.1,-9) -- (axis cs:54.5,-9);
\draw[black!35, line width=.7pt] (axis cs:16.0,-10) -- (axis cs:30.5,-10);
\draw[black!35, line width=.7pt] (axis cs:25.4,-11) -- (axis cs:42.8,-11);
\draw[black!35, line width=.7pt] (axis cs:22.4,-12) -- (axis cs:38.4,-12);
\addplot[only marks, mark=o, mark size=1.8pt, mark options={draw=black!70, fill=white, line width=.6pt}] coordinates {(37.8,-2) (49.9,-3) (54.5,-4) (50.2,-5) (41.7,-7) (36.5,-8) (38.1,-9) (16.0,-10) (25.4,-11) (22.4,-12)};
\addplot[only marks, mark=square*, mark size=1.5pt, mark options={draw=dotqwen!80!black, fill=dotqwen, line width=.4pt}] coordinates {(48.7,-2) (56.9,-3) (56.0,-4) (54.8,-5) (49.6,-7) (45.2,-8) (49.3,-9) (26.1,-10) (35.8,-11) (33.9,-12)};
\addplot[only marks, mark=*, mark size=2.0pt, mark options={draw=dotours!80!black, fill=dotours, line width=.4pt}] coordinates {(52.4,-2) (59.0,-3) (63.3,-4) (63.1,-5) (58.8,-7) (49.0,-8) (54.5,-9) (30.5,-10) (42.8,-11) (38.4,-12)};
\node[anchor=east, font=\scriptsize, inner sep=3pt] at (axis cs:37.8,-2) {37.8$^\dagger$};
\node[anchor=west, font=\scriptsize, inner sep=3pt] at (axis cs:52.4,-2) {52.4};
\node[anchor=east, font=\scriptsize, inner sep=3pt] at (axis cs:49.9,-3) {49.9$^\dagger$};
\node[anchor=west, font=\scriptsize, inner sep=3pt] at (axis cs:59.0,-3) {59.0};
\node[anchor=east, font=\scriptsize, inner sep=3pt] at (axis cs:54.5,-4) {54.5$^\dagger$};
\node[anchor=west, font=\scriptsize, inner sep=3pt] at (axis cs:63.3,-4) {63.3};
\node[anchor=south, font=\scriptsize, inner sep=0pt] at ([yshift=1.6pt]axis cs:56.0,-4) {$\dagger$};
\node[anchor=east, font=\scriptsize, inner sep=3pt] at (axis cs:50.2,-5) {50.2};
\node[anchor=west, font=\scriptsize, inner sep=3pt] at (axis cs:63.1,-5) {63.1};
\node[anchor=south, font=\scriptsize, inner sep=0pt] at ([yshift=1.6pt]axis cs:54.8,-5) {$\dagger$};
\node[anchor=east, font=\scriptsize, inner sep=3pt] at (axis cs:41.7,-7) {41.7$^\dagger$};
\node[anchor=west, font=\scriptsize, inner sep=3pt] at (axis cs:58.8,-7) {58.8};
\node[anchor=south, font=\scriptsize, inner sep=0pt] at ([yshift=1.6pt]axis cs:49.6,-7) {$\dagger$};
\node[anchor=east, font=\scriptsize, inner sep=3pt] at (axis cs:36.5,-8) {36.5$^\dagger$};
\node[anchor=west, font=\scriptsize, inner sep=3pt] at (axis cs:49.0,-8) {49.0};
\node[anchor=east, font=\scriptsize, inner sep=3pt] at (axis cs:38.1,-9) {38.1$^\dagger$};
\node[anchor=west, font=\scriptsize, inner sep=3pt] at (axis cs:54.5,-9) {54.5};
\node[anchor=south, font=\scriptsize, inner sep=0pt] at ([yshift=1.6pt]axis cs:49.3,-9) {$\dagger$};
\node[anchor=east, font=\scriptsize, inner sep=3pt] at (axis cs:16.0,-10) {16.0$^\dagger$};
\node[anchor=west, font=\scriptsize, inner sep=3pt] at (axis cs:30.5,-10) {30.5};
\node[anchor=south, font=\scriptsize, inner sep=0pt] at ([yshift=1.6pt]axis cs:26.1,-10) {$\dagger$};
\node[anchor=east, font=\scriptsize, inner sep=3pt] at (axis cs:25.4,-11) {25.4$^\dagger$};
\node[anchor=west, font=\scriptsize, inner sep=3pt] at (axis cs:42.8,-11) {42.8};
\node[anchor=south, font=\scriptsize, inner sep=0pt] at ([yshift=1.6pt]axis cs:35.8,-11) {$\dagger$};
\node[anchor=east, font=\scriptsize, inner sep=3pt] at (axis cs:22.4,-12) {22.4$^\dagger$};
\node[anchor=west, font=\scriptsize, inner sep=3pt] at (axis cs:38.4,-12) {38.4};
\node[anchor=south, font=\scriptsize, inner sep=0pt] at ([yshift=1.6pt]axis cs:33.9,-12) {$\dagger$};
\node[anchor=east, font=\scriptsize\bfseries, inner sep=0pt] at ([xshift=-3pt]axis cs:10,-1) {(a) First-stage retrievers};
\node[anchor=east, font=\scriptsize\bfseries, inner sep=0pt] at ([xshift=-3pt]axis cs:10,-6) {(b) Agent backbones};
\end{axis}
\begin{axis}[dotpanel, name=stp, width=7.2cm, at={(acc.east)}, anchor=west, xshift=.7cm, xmin=10, xmax=76, xtick={10,20,30,40,50,60,70}, xlabel={Agent steps $\downarrow$}, ymin=-12.7, ymax=-0.3, ytick={-2,-3,-4,-5,-7,-8,-9,-10,-11,-12}, yticklabels={}]
\draw[gray!45, line width=.3pt] (axis cs:10,-5.5) -- (axis cs:76,-5.5);
\draw[black!35, line width=.7pt] (axis cs:66.2,-2) -- (axis cs:56.7,-2);
\draw[black!35, line width=.7pt] (axis cs:62.5,-3) -- (axis cs:55.8,-3);
\draw[black!35, line width=.7pt] (axis cs:59.7,-4) -- (axis cs:53.0,-4);
\draw[black!35, line width=.7pt] (axis cs:62.6,-5) -- (axis cs:53.1,-5);
\draw[black!35, line width=.7pt] (axis cs:68.9,-7) -- (axis cs:57.7,-7);
\draw[black!35, line width=.7pt] (axis cs:50.4,-8) -- (axis cs:46.2,-8);
\draw[black!35, line width=.7pt] (axis cs:29.1,-9) -- (axis cs:26.3,-9);
\draw[black!35, line width=.7pt] (axis cs:22.2,-10) -- (axis cs:17.9,-10);
\draw[black!35, line width=.7pt] (axis cs:28.4,-11) -- (axis cs:23.8,-11);
\draw[black!35, line width=.7pt] (axis cs:24.8,-12) -- (axis cs:19.9,-12);
\addplot[only marks, mark=o, mark size=1.8pt, mark options={draw=black!70, fill=white, line width=.6pt}] coordinates {(66.2,-2) (62.5,-3) (59.7,-4) (62.6,-5) (68.9,-7) (50.4,-8) (29.1,-9) (22.2,-10) (28.4,-11) (24.8,-12)};
\addplot[only marks, mark=square*, mark size=1.5pt, mark options={draw=dotqwen!80!black, fill=dotqwen, line width=.4pt}] coordinates {(60.3,-2) (58.2,-3) (57.6,-4) (59.6,-5) (63.5,-7) (48.9,-8) (27.5,-9) (20.8,-10) (25.1,-11) (20.8,-12)};
\addplot[only marks, mark=*, mark size=2.0pt, mark options={draw=dotours!80!black, fill=dotours, line width=.4pt}] coordinates {(56.7,-2) (55.8,-3) (53.0,-4) (53.1,-5) (57.7,-7) (46.2,-8) (26.3,-9) (17.9,-10) (23.8,-11) (19.9,-12)};
\node[anchor=west, font=\scriptsize, inner sep=3pt] at (axis cs:66.2,-2) {66.2};
\node[anchor=east, font=\scriptsize, inner sep=3pt] at (axis cs:56.7,-2) {56.7};
\node[anchor=west, font=\scriptsize, inner sep=3pt] at (axis cs:62.5,-3) {62.5};
\node[anchor=east, font=\scriptsize, inner sep=3pt] at (axis cs:55.8,-3) {55.8};
\node[anchor=west, font=\scriptsize, inner sep=3pt] at (axis cs:59.7,-4) {59.7};
\node[anchor=east, font=\scriptsize, inner sep=3pt] at (axis cs:53.0,-4) {53.0};
\node[anchor=west, font=\scriptsize, inner sep=3pt] at (axis cs:62.6,-5) {62.6};
\node[anchor=east, font=\scriptsize, inner sep=3pt] at (axis cs:53.1,-5) {53.1};
\node[anchor=west, font=\scriptsize, inner sep=3pt] at (axis cs:68.9,-7) {68.9};
\node[anchor=east, font=\scriptsize, inner sep=3pt] at (axis cs:57.7,-7) {57.7};
\node[anchor=west, font=\scriptsize, inner sep=3pt] at (axis cs:50.4,-8) {50.4};
\node[anchor=east, font=\scriptsize, inner sep=3pt] at (axis cs:46.2,-8) {46.2};
\node[anchor=west, font=\scriptsize, inner sep=3pt] at (axis cs:29.1,-9) {29.1};
\node[anchor=east, font=\scriptsize, inner sep=3pt] at (axis cs:26.3,-9) {26.3};
\node[anchor=west, font=\scriptsize, inner sep=3pt] at (axis cs:22.2,-10) {22.2};
\node[anchor=east, font=\scriptsize, inner sep=3pt] at (axis cs:17.9,-10) {17.9};
\node[anchor=west, font=\scriptsize, inner sep=3pt] at (axis cs:28.4,-11) {28.4};
\node[anchor=east, font=\scriptsize, inner sep=3pt] at (axis cs:23.8,-11) {23.8};
\node[anchor=west, font=\scriptsize, inner sep=3pt] at (axis cs:24.8,-12) {24.8};
\node[anchor=east, font=\scriptsize, inner sep=3pt] at (axis cs:19.9,-12) {19.9};
\end{axis}
\node[anchor=south, font=\scriptsize, yshift=3pt] at (acc.north east) {%
  \tikz[baseline=-.6ex]\draw[black!70, fill=white, line width=.6pt] (0,0) circle (1.8pt);~No reranker\quad
  \tikz[baseline=-.6ex]\filldraw[fill=dotqwen, draw=dotqwen!80!black, line width=.4pt] (-1.5pt,-1.5pt) rectangle (1.5pt,1.5pt);~Qwen3-Reranker\quad
  \tikz[baseline=-.6ex]\filldraw[fill=dotours, draw=dotours!80!black, line width=.4pt] (0,0) circle (2pt);~GainRank};
\end{tikzpicture}%
}
\caption{GainRank across first-stage retrievers and agent backbones on BrowseComp-Plus. Official-judge accuracy (left, higher is better) and average agent steps (right, lower is better) for (a)~first-stage retrievers with Tongyi and (b)~agent backbones with Qwen3-Emb-0.6B. Grey lines connect no reranking and GainRank. $^\dagger$ marks accuracy significantly lower than GainRank ($p<0.05$, Holm-corrected for each baseline over the settings in this figure).}
\label{fig:results-gain}
\end{figure*}

We evaluate transfer across first-stage retrievers and agent backbones on BrowseComp-Plus using the same trained reranker, without further fine-tuning.

\textbf{Across first-stage retrievers.} Although trained only on BM25 candidates, GainRank remains effective across all eight first-stage retrievers with Tongyi held fixed (Figure~\ref{fig:results-gain}(a) and Table~\ref{tab:reranker-comparison}). We examine this through two comparisons. First, compared with no reranking, GainRank improves official-judge accuracy and gold coverage on every retriever, with accuracy gains of 4.5--17.1 percentage points. The gains shrink as the first stage becomes stronger, from 17.1 points with Qwen3-Emb-0.6B and 14.6 with BM25 to 4.5 with ITER-4B, whose gold coverage without reranking is already 0.732, although accuracy after reranking still tends to be higher with stronger first stages. Second, compared with Qwen3-Reranker, which has the same architecture and size but lacks our input and training, GainRank improves accuracy on all eight retrievers by 2.1--9.2 points. The improvements therefore come from our input and training, not from reranking alone.

\textbf{Across agent backbones.} Although trained on Tongyi trajectories, GainRank also improves accuracy with the other five agent backbones, with Qwen3-Emb-0.6B as the first stage (Figure~\ref{fig:results-gain}(b)). The same pattern holds across all six backbones: official-judge accuracy improves by 12.5--17.4 percentage points over no reranking and by 3.8--9.2 points over Qwen3-Reranker. Better reranking also allows a smaller agent to outperform a larger one: with GainRank, Qwen3.5-4B reaches 30.5\%, compared with 22.4\% for Qwen3.5-27B without reranking.

\textbf{Efficiency across settings.} The efficiency gains also transfer across these settings. Relative to no reranking, GainRank reduces agent steps in every BrowseComp-Plus setting in Figure~\ref{fig:results-gain} and Table~\ref{tab:reranker-comparison}, by up to 11.2 steps per question with Tongyi and Qwen3-Emb-0.6B. Among the compared rerankers, it uses the fewest steps in every setting except ITER-4B, where monoT5 and BGE use 1.5 and 0.1 fewer steps.

\section{Analysis}
\label{sec:analysis}

This section examines why GainRank improves search. We first identify which inputs and training targets contribute to its gains (Section~\ref{sec:ablation}), then examine how its ranking differs from that of relevance rerankers (Section~\ref{sec:behaviour}). Finally, we examine how its advantage over relevance rerankers changes when the agent has fewer turns to search (Section~\ref{sec:budget-evidence}).

\subsection{Input and Training Target}
\label{sec:ablation}
Which inputs and training targets contribute to the reranker's performance? We vary each separately with Tongyi and Qwen3-Emb-0.6B (Table~\ref{tab:ablations}).

\textbf{Input ablations.} Visit history improves reranking beyond the main question and pre-search reasoning. All input variants use the same gain labels and training procedure. Adding visit history to the main question, pre-search reasoning, and sub-query ($Q + r + q + H$) raises official-judge accuracy from 54.9\% to 58.8\%, increases gold coverage from 0.728 to 0.743, and reduces average agent steps by 1.9. Trained on the sub-query alone ($q$), the reranker only matches the pretrained base (49.6\%), suggesting that the gain labels cannot be learned without the main question and visit history on which they depend. Adding the main question ($Q + q$) raises accuracy to 53.7\%. Added to the main question and sub-query, visit history ($Q + q + H$, 56.9\%) contributes more than pre-search reasoning ($Q + r + q$, 54.9\%). The variant without visit history ($Q + r + q$) uses the same input fields as ACARe~\cite{acare2026}; it tests the input configuration rather than the ACARe model itself.

\begin{table*}[tbp]
\centering
\footnotesize
\caption{Ablations of the reranker input and training target on BrowseComp-Plus, with Tongyi and Qwen3-Emb-0.6B. Input: $Q$ = main question, $r$ = pre-search reasoning, $H$ = visit history (title and post-visit interpretation of each visited document), $q$ = sub-query. Novelty denotes training with $1-p_{\mathrm{cov}}$ as the target. None (zero-shot) uses the pretrained base model with the full input and no further fine-tuning. Best value per block is bold. $^\dagger$ marks official-judge accuracy significantly lower than the full model ($p<0.05$, Holm-corrected over the seven comparisons of the full model with the other variants).}
\label{tab:ablations}
\begin{tabular*}{\textwidth}{@{\extracolsep{\fill}}llccccccc}
\toprule
\multirow{2}{*}[-0.5ex]{Input} & \multirow{2}{*}[-0.5ex]{Target} & \multicolumn{3}{c}{Accuracy (\%)} & \multicolumn{2}{c}{Coverage} & \multicolumn{2}{c}{Efficiency (Avg.)} \\
\cmidrule(lr){3-5}\cmidrule(lr){6-7}\cmidrule(lr){8-9}
 & & Official & Thinking & GPT-4o-mini & Gold & Evidence & Steps & Tokens (k)  \\
\midrule
\multicolumn{9}{@{}l}{\textit{Baselines}} \\
\multicolumn{2}{@{}l}{\quad No reranker} & 41.7 & 43.0 & 38.8 & .536 & .529 & 68.9 & 3697 \\
\multicolumn{2}{@{}l}{\quad Qwen3-Reranker (base model)} & 49.6 & 50.5 & 47.8 & .666 & .645 & 63.5 & 3335 \\
\midrule
\multicolumn{9}{@{}l}{\textit{Input ablations}} \\
\quad $q$ & Gain & 49.6$^\dagger$ & 49.9 & 47.2 & .646 & .613 & 62.9 & 3323 \\
\quad $Q + q$ & Gain & 53.7$^\dagger$ & 54.6 & 51.0 & .703 & .669 & 60.0 & 3102 \\
\quad $Q + r + q$ & Gain & 54.9$^\dagger$ & 55.8 & 51.9 & .728 & .706 & 59.6 & 3063 \\
\quad $Q + q + H$ & Gain & 56.9 & 58.0 & 54.9 & .727 & .706 & 58.6 & 3021 \\
\quad $Q + r + q + H$ (full) & Gain & \textbf{58.8} & \textbf{58.6} & \textbf{55.9} & \textbf{.743} & \textbf{.727} & \textbf{57.7} & \textbf{2929} \\
\midrule
\multicolumn{9}{@{}l}{\textit{Training-target ablations}} \\
\quad $Q + r + q + H$ & None (zero-shot) & 53.5$^\dagger$ & 53.5 & 50.7 & .697 & .659 & 61.6 & 3215 \\
\quad $Q + r + q + H$ & Relevance & 53.9$^\dagger$ & 53.0 & 51.3 & .726 & .700 & 59.3 & 3088 \\
\quad $Q + r + q + H$ & Novelty & 33.3$^\dagger$ & 33.9 & 31.3 & .336 & .310 & 85.0 & 4773 \\
\quad $Q + r + q + H$ & Gain & \textbf{58.8} & \textbf{58.6} & \textbf{55.9} & \textbf{.743} & \textbf{.727} & \textbf{57.7} & \textbf{2929} \\
\bottomrule
\end{tabular*}
\end{table*}

\textbf{Input without fine-tuning.} The full input helps even without fine-tuning: giving the pretrained Qwen3-Reranker the full input raises official-judge accuracy from 49.6\% with the sub-query alone (base model) to 53.5\% (zero-shot).

\textbf{Training supervision.} Marginal-gain supervision outperforms training on either relevance or novelty alone. With the full input and training procedure held fixed, it achieves 58.8\% official-judge accuracy, compared with 53.9\% for relevance-only and 33.3\% for novelty-only training. Relevance-only training brings almost no benefit: its accuracy is close to that of the same model without fine-tuning (53.5\%), as relevance labels do not discount information already covered by previously visited documents. Novelty-only training yields a reranker that no longer ranks by relevance: by rewarding uncovered information whether or not it helps answer the main question, it lowers gold coverage below that of no reranking (0.336 vs.\ 0.536), reduces accuracy below no reranking (41.7\%), and raises average agent steps to 85.0.

\subsection{Ranking Behaviour}
\label{sec:behaviour}

How does GainRank's ranking differ from that of relevance rerankers? With Tongyi and Qwen3-Emb-0.6B, we examine how it orders visited and unvisited documents and whether it returns more relevant documents not seen in earlier searches.

\begin{table*}[tbp]
\centering
\footnotesize
\caption{Ranking of relevant documents by each reranker, with Tongyi and Qwen3-Emb-0.6B. Visited-ahead pairs: percentage of visited--unvisited pairs in the same top ten where the visited document ranks higher. Rank of gold: average position within the top ten. Docs per search: average counts of gold documents, new gold documents, and new evidence documents. New documents have not appeared in earlier search results. GainRank w/o visit history omits $H$ from the input; GainRank w/o coverage keeps the full input but is trained on relevance alone. Lower is better for visited-ahead pairs, and higher for documents per search; for rank of gold, lower is better for unvisited and higher for visited documents. Bold marks the best values.}
\label{tab:behaviour}
\begin{tabular*}{\textwidth}{@{\extracolsep{\fill}}lccccccc}
\toprule
\multirow{2}{*}[-0.5ex]{Reranker} & \multicolumn{2}{c}{Visited-ahead pairs (\%)} & \multicolumn{2}{c}{Rank of gold (Avg.)} & \multicolumn{3}{c}{Docs per search (Avg.)} \\
\cmidrule(lr){2-3}\cmidrule(lr){4-5}\cmidrule(lr){6-8}
 & Gold & Evidence & Visited & Unvisited & Gold & New gold & New evidence \\
\midrule
None & 64.5 & 57.5 & 2.8 & 3.6 & .466 & .097 & .185 \\
Qwen3-Reranker & 63.0 & 61.5 & 2.6 & 3.6 & .695 & .127 & .242 \\
BGE & 56.4 & 55.4 & 3.0 & 3.4 & .674 & .136 & .257 \\
monoT5 & 56.6 & 56.5 & 2.5 & 3.3 & .756 & .144 & .282 \\
\midrule
GainRank w/o visit history & 62.9 & 60.3 & 2.4 & 3.3 & .817 & .150 & .289 \\
GainRank w/o coverage & 55.3 & 59.4 & 2.4 & 3.0 & .851 & .153 & .295 \\
GainRank (Ours) & \textbf{5.7} & \textbf{10.0} & \textbf{4.0} & \textbf{2.4} & \textbf{.854} & \textbf{.173} & \textbf{.315} \\
\bottomrule
\end{tabular*}
\end{table*}

\begin{figure*}[t]
\centering
\input{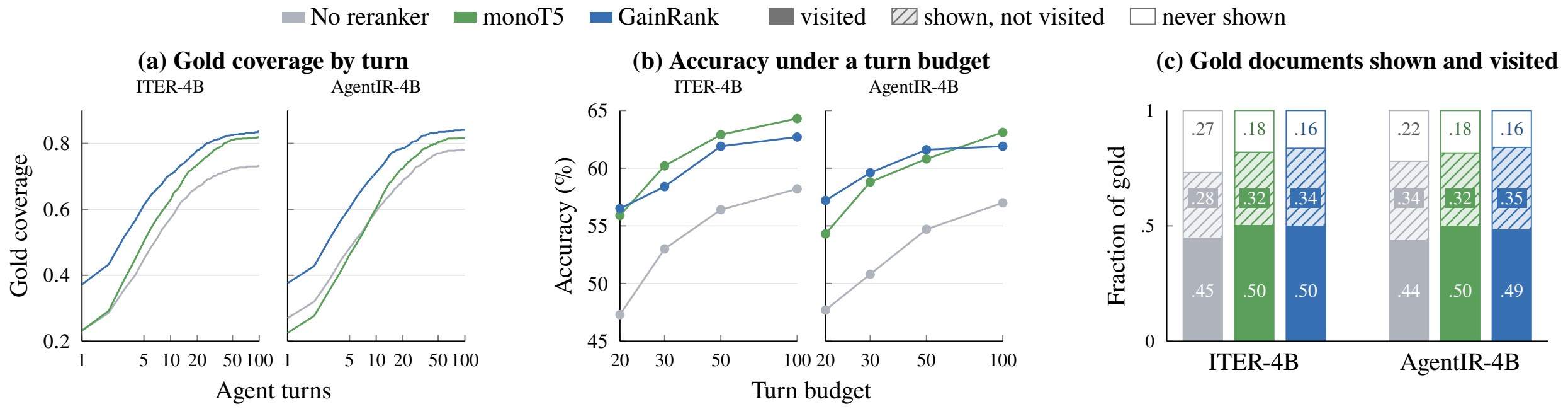}
\definecolor{monogreen}{RGB}{90,160,90}
\pgfplotsset{
  evpanel/.style={scale only axis, width=4.3cm, height=2.6cm,
    axis x line*=bottom, axis y line*=left, axis line style={line width=.4pt},
    ymajorgrids, grid style={gray!25,line width=.3pt},
    major tick length=2pt, tick style={line width=.4pt},
    tick label style={font=\tiny}, label style={font=\scriptsize},
    title style={font=\scriptsize\bfseries, yshift=-4pt}},
  covpanel/.style={evpanel, width=2.0cm, xmin=1, xmax=100, ymin=0.2, ymax=0.9,
    xtick={1,5,10,20,50,100}, xticklabels={1,5,10,20,50,100}, ytick={0.2,0.4,0.6,0.8},
    yticklabel style={/pgf/number format/fixed, /pgf/number format/precision=1},
    xlabel={Agent turns}, ylabel={Gold coverage}, ylabel style={yshift=-4pt},
    every axis plot/.append style={line width=.6pt, mark=none}},
  subpanel/.style={title style={font=\tiny, yshift=-2pt, text height=1.5ex, text depth=.4ex}},
}
\resizebox{\textwidth}{!}{%
\begin{tikzpicture}
\begin{axis}[covpanel, subpanel, xmode=log, title={ITER-4B}, name=a1, xlabel={}]
\addplot[basegray] coordinates {(1,0.232) (2,0.286) (3,0.357) (4,0.401) (5,0.449) (6,0.485) (7,0.511) (8,0.539) (9,0.557) (10,0.573) (11,0.588) (12,0.606) (13,0.621) (14,0.629) (15,0.635) (16,0.644) (17,0.653) (18,0.658) (19,0.661) (20,0.668) (21,0.671) (22,0.673) (23,0.676) (24,0.683) (25,0.686) (26,0.691) (27,0.691) (28,0.694) (29,0.695) (30,0.700) (31,0.701) (32,0.701) (33,0.703) (34,0.707) (35,0.708) (36,0.709) (37,0.709) (38,0.710) (39,0.713) (40,0.714) (41,0.714) (42,0.715) (43,0.715) (44,0.717) (45,0.718) (46,0.718) (47,0.720) (48,0.721) (49,0.722) (50,0.723) (51,0.723) (52,0.723) (53,0.725) (54,0.725) (55,0.725) (56,0.725) (57,0.726) (58,0.726) (59,0.726) (60,0.727) (61,0.727) (62,0.727) (63,0.727) (64,0.727) (65,0.727) (66,0.727) (67,0.727) (68,0.727) (69,0.727) (70,0.727) (71,0.727) (72,0.729) (73,0.729) (74,0.730) (75,0.730) (76,0.730) (77,0.730) (78,0.730) (79,0.730) (80,0.730) (81,0.730) (82,0.730) (83,0.730) (84,0.730) (85,0.730) (86,0.730) (87,0.730) (88,0.730) (89,0.730) (90,0.730) (91,0.730) (92,0.730) (93,0.730) (94,0.730) (95,0.731) (96,0.731) (97,0.731) (98,0.731) (99,0.732) (100,0.732)};
\addplot[monogreen] coordinates {(1,0.232) (2,0.292) (3,0.387) (4,0.450) (5,0.503) (6,0.543) (7,0.572) (8,0.594) (9,0.613) (10,0.629) (11,0.652) (12,0.661) (13,0.675) (14,0.692) (15,0.704) (16,0.715) (17,0.719) (18,0.726) (19,0.730) (20,0.735) (21,0.740) (22,0.745) (23,0.749) (24,0.755) (25,0.759) (26,0.761) (27,0.765) (28,0.769) (29,0.772) (30,0.776) (31,0.781) (32,0.782) (33,0.784) (34,0.787) (35,0.787) (36,0.789) (37,0.791) (38,0.792) (39,0.796) (40,0.800) (41,0.802) (42,0.802) (43,0.803) (44,0.805) (45,0.807) (46,0.807) (47,0.808) (48,0.810) (49,0.811) (50,0.811) (51,0.811) (52,0.811) (53,0.813) (54,0.813) (55,0.814) (56,0.814) (57,0.814) (58,0.814) (59,0.814) (60,0.814) (61,0.814) (62,0.814) (63,0.814) (64,0.815) (65,0.815) (66,0.815) (67,0.815) (68,0.815) (69,0.815) (70,0.815) (71,0.815) (72,0.815) (73,0.815) (74,0.816) (75,0.816) (76,0.816) (77,0.817) (78,0.817) (79,0.817) (80,0.817) (81,0.817) (82,0.817) (83,0.817) (84,0.817) (85,0.817) (86,0.817) (87,0.817) (88,0.817) (89,0.817) (90,0.817) (91,0.817) (92,0.817) (93,0.818) (94,0.818) (95,0.818) (96,0.818) (97,0.819) (98,0.819) (99,0.819) (100,0.819)};
\addplot[oursblue] coordinates {(1,0.372) (2,0.433) (3,0.517) (4,0.567) (5,0.613) (6,0.643) (7,0.662) (8,0.677) (9,0.697) (10,0.706) (11,0.713) (12,0.725) (13,0.734) (14,0.739) (15,0.746) (16,0.754) (17,0.761) (18,0.766) (19,0.773) (20,0.779) (21,0.781) (22,0.786) (23,0.788) (24,0.794) (25,0.798) (26,0.801) (27,0.802) (28,0.804) (29,0.806) (30,0.808) (31,0.810) (32,0.810) (33,0.811) (34,0.813) (35,0.813) (36,0.814) (37,0.816) (38,0.818) (39,0.819) (40,0.820) (41,0.820) (42,0.822) (43,0.823) (44,0.823) (45,0.824) (46,0.824) (47,0.824) (48,0.825) (49,0.825) (50,0.825) (51,0.825) (52,0.827) (53,0.827) (54,0.827) (55,0.827) (56,0.827) (57,0.827) (58,0.828) (59,0.828) (60,0.829) (61,0.829) (62,0.829) (63,0.829) (64,0.829) (65,0.829) (66,0.829) (67,0.829) (68,0.829) (69,0.830) (70,0.830) (71,0.831) (72,0.831) (73,0.831) (74,0.831) (75,0.831) (76,0.831) (77,0.831) (78,0.831) (79,0.831) (80,0.831) (81,0.831) (82,0.831) (83,0.832) (84,0.832) (85,0.832) (86,0.832) (87,0.832) (88,0.833) (89,0.833) (90,0.834) (91,0.834) (92,0.834) (93,0.834) (94,0.834) (95,0.834) (96,0.834) (97,0.836) (98,0.836) (99,0.836) (100,0.836)};
\end{axis}
\begin{axis}[covpanel, subpanel, xmode=log, title={AgentIR-4B}, name=b, at={(a1.south east)}, xshift=.32cm, yticklabels={}, ylabel={}, xlabel={}]
\addplot[basegray] coordinates {(1,0.270) (2,0.320) (3,0.389) (4,0.446) (5,0.482) (6,0.511) (7,0.533) (8,0.558) (9,0.577) (10,0.594) (11,0.610) (12,0.620) (13,0.633) (14,0.641) (15,0.649) (16,0.661) (17,0.667) (18,0.675) (19,0.678) (20,0.688) (21,0.693) (22,0.696) (23,0.700) (24,0.706) (25,0.710) (26,0.716) (27,0.723) (28,0.728) (29,0.730) (30,0.731) (31,0.732) (32,0.735) (33,0.739) (34,0.741) (35,0.743) (36,0.746) (37,0.749) (38,0.751) (39,0.753) (40,0.755) (41,0.756) (42,0.758) (43,0.762) (44,0.763) (45,0.764) (46,0.765) (47,0.767) (48,0.769) (49,0.770) (50,0.770) (51,0.770) (52,0.770) (53,0.771) (54,0.771) (55,0.772) (56,0.773) (57,0.775) (58,0.775) (59,0.775) (60,0.776) (61,0.776) (62,0.776) (63,0.776) (64,0.778) (65,0.778) (66,0.778) (67,0.778) (68,0.778) (69,0.778) (70,0.778) (71,0.778) (72,0.778) (73,0.778) (74,0.778) (75,0.778) (76,0.778) (77,0.778) (78,0.778) (79,0.779) (80,0.779) (81,0.779) (82,0.779) (83,0.779) (84,0.779) (85,0.779) (86,0.779) (87,0.779) (88,0.779) (89,0.779) (90,0.779) (91,0.779) (92,0.780) (93,0.780) (94,0.780) (95,0.780) (96,0.780) (97,0.780) (98,0.780) (99,0.780) (100,0.780)};
\addplot[monogreen] coordinates {(1,0.225) (2,0.277) (3,0.357) (4,0.413) (5,0.462) (6,0.496) (7,0.526) (8,0.555) (9,0.583) (10,0.603) (11,0.626) (12,0.647) (13,0.664) (14,0.679) (15,0.686) (16,0.697) (17,0.706) (18,0.714) (19,0.722) (20,0.724) (21,0.732) (22,0.737) (23,0.744) (24,0.746) (25,0.752) (26,0.755) (27,0.759) (28,0.761) (29,0.764) (30,0.768) (31,0.771) (32,0.776) (33,0.781) (34,0.783) (35,0.784) (36,0.786) (37,0.787) (38,0.788) (39,0.790) (40,0.791) (41,0.795) (42,0.796) (43,0.796) (44,0.798) (45,0.798) (46,0.798) (47,0.798) (48,0.801) (49,0.803) (50,0.804) (51,0.804) (52,0.805) (53,0.805) (54,0.807) (55,0.807) (56,0.808) (57,0.809) (58,0.809) (59,0.810) (60,0.811) (61,0.812) (62,0.813) (63,0.814) (64,0.814) (65,0.815) (66,0.815) (67,0.815) (68,0.815) (69,0.815) (70,0.815) (71,0.815) (72,0.815) (73,0.815) (74,0.815) (75,0.815) (76,0.815) (77,0.815) (78,0.815) (79,0.815) (80,0.815) (81,0.815) (82,0.815) (83,0.815) (84,0.816) (85,0.816) (86,0.816) (87,0.816) (88,0.816) (89,0.816) (90,0.816) (91,0.816) (92,0.816) (93,0.816) (94,0.816) (95,0.816) (96,0.816) (97,0.816) (98,0.816) (99,0.816) (100,0.816)};
\addplot[oursblue] coordinates {(1,0.376) (2,0.428) (3,0.512) (4,0.567) (5,0.604) (6,0.638) (7,0.662) (8,0.682) (9,0.698) (10,0.712) (11,0.725) (12,0.736) (13,0.749) (14,0.763) (15,0.772) (16,0.775) (17,0.780) (18,0.782) (19,0.783) (20,0.786) (21,0.787) (22,0.791) (23,0.794) (24,0.797) (25,0.803) (26,0.805) (27,0.807) (28,0.807) (29,0.809) (30,0.813) (31,0.817) (32,0.820) (33,0.823) (34,0.824) (35,0.824) (36,0.824) (37,0.827) (38,0.828) (39,0.828) (40,0.830) (41,0.831) (42,0.831) (43,0.831) (44,0.831) (45,0.831) (46,0.831) (47,0.831) (48,0.832) (49,0.833) (50,0.834) (51,0.835) (52,0.835) (53,0.835) (54,0.835) (55,0.835) (56,0.835) (57,0.835) (58,0.835) (59,0.835) (60,0.835) (61,0.836) (62,0.836) (63,0.836) (64,0.836) (65,0.836) (66,0.837) (67,0.837) (68,0.838) (69,0.838) (70,0.838) (71,0.838) (72,0.838) (73,0.838) (74,0.838) (75,0.839) (76,0.839) (77,0.840) (78,0.840) (79,0.840) (80,0.840) (81,0.840) (82,0.840) (83,0.840) (84,0.840) (85,0.840) (86,0.840) (87,0.840) (88,0.840) (89,0.840) (90,0.840) (91,0.841) (92,0.841) (93,0.841) (94,0.841) (95,0.841) (96,0.841) (97,0.841) (98,0.841) (99,0.841) (100,0.841)};
\end{axis}
\node[font=\scriptsize, anchor=north] at ([xshift=.16cm, yshift=-.32cm]a1.south east) {Agent turns};
\node[font=\scriptsize\bfseries, anchor=south] at ([xshift=.16cm, yshift=.28cm]a1.north east) {(a) Gold coverage by turn};
\begin{axis}[evpanel, subpanel, width=2.0cm, name=b1, at={(b.south east)}, anchor=south west, xshift=1.75cm, title={ITER-4B}, xmode=log, xmin=20, xmax=100, ymin=45, ymax=65, clip=false,
  xtick={20,30,50,100}, xticklabels={20,30,50,100}, ytick={45,50,55,60}, extra y ticks={65}, extra y tick style={grid=none}, ylabel={Accuracy (\%)}, ylabel style={yshift=-4pt}, every axis plot/.append style={line width=.6pt}]
\addplot[basegray, mark=*, mark size=1.2pt] coordinates {(20,47.3) (30,53.0) (50,56.4) (100,58.2)};
\addplot[monogreen, mark=*, mark size=1.2pt] coordinates {(20,55.9) (30,60.2) (50,62.9) (100,64.3)};
\addplot[oursblue, mark=*, mark size=1.2pt] coordinates {(20,56.5) (30,58.4) (50,61.9) (100,62.7)};
\end{axis}
\begin{axis}[evpanel, subpanel, width=2.0cm, name=c, at={(b1.south east)}, xshift=.32cm, title={AgentIR-4B}, xmode=log, xmin=20, xmax=100, ymin=45, ymax=65, clip=false,
  xtick={20,30,50,100}, xticklabels={20,30,50,100}, ytick={45,50,55,60}, extra y ticks={65}, extra y tick style={grid=none}, yticklabels={}, extra y tick labels={}, every axis plot/.append style={line width=.6pt}]
\addplot[basegray, mark=*, mark size=1.2pt] coordinates {(20,47.7) (30,50.8) (50,54.7) (100,57.0)};
\addplot[monogreen, mark=*, mark size=1.2pt] coordinates {(20,54.3) (30,58.8) (50,60.8) (100,63.1)};
\addplot[oursblue, mark=*, mark size=1.2pt] coordinates {(20,57.2) (30,59.6) (50,61.6) (100,61.9)};
\end{axis}
\node[font=\scriptsize, anchor=north] at ([xshift=.16cm, yshift=-.32cm]b1.south east) {Turn budget};
\node[font=\scriptsize\bfseries, anchor=south] at ([xshift=.16cm, yshift=.28cm]b1.north east) {(b) Accuracy under a turn budget};
\begin{axis}[evpanel, name=d, at={(c.south east)}, anchor=south west, xshift=1.85cm,
  title={(c) Gold documents shown and visited}, title style={yshift=.3cm-2.4pt}, xmin=0.3, xmax=7.7, ymin=0, ymax=1, ymajorgrids=false,
  xtick={2,6}, xticklabels={ITER-4B, AgentIR-4B}, xtick style={draw=none}, x tick label style={font=\scriptsize},
  ytick={0,0.5}, yticklabels={0,.5}, extra y ticks={1}, extra y tick labels={1}, extra y tick style={major tick length=0pt},
  ylabel={Fraction of gold}, ylabel style={yshift=-4pt}, clip=false, axis on top]
\fill[basegray] (axis cs:0.62,0) rectangle (axis cs:1.38,0.451);
\fill[basegray!18] (axis cs:0.62,0.451) rectangle (axis cs:1.38,0.731);
\pgfplotsextra{\begin{scope}\clip (axis cs:0.62,0.451) rectangle (axis cs:1.38,0.731);
\path (axis cs:0.62,0.451) coordinate (h0);
\foreach \i in {-30,...,6} \draw[basegray, line width=.5pt, shift={(h0)}] (\i*3.4pt,0) -- ++(4cm,4cm);
\end{scope}}
\draw[basegray, line width=.4pt] (axis cs:0.62,0.731) -- (axis cs:1.38,0.731);
\node[font=\tiny, text=white] at (axis cs:1,0.22) {.45};
\node[font=\tiny, fill=basegray, inner sep=1pt, text=white] at (axis cs:1,0.62) {.28};
\node[font=\tiny, text=black!65] at (axis cs:1,0.92) {.27};
\fill[monogreen] (axis cs:1.62,0) rectangle (axis cs:2.38,0.504);
\fill[monogreen!18] (axis cs:1.62,0.504) rectangle (axis cs:2.38,0.819);
\pgfplotsextra{\begin{scope}\clip (axis cs:1.62,0.504) rectangle (axis cs:2.38,0.819);
\path (axis cs:1.62,0.504) coordinate (h0);
\foreach \i in {-30,...,6} \draw[monogreen, line width=.5pt, shift={(h0)}] (\i*3.4pt,0) -- ++(4cm,4cm);
\end{scope}}
\draw[monogreen, line width=.4pt] (axis cs:1.62,0.819) -- (axis cs:2.38,0.819);
\node[font=\tiny, text=white] at (axis cs:2,0.22) {.50};
\node[font=\tiny, fill=monogreen, inner sep=1pt, text=white] at (axis cs:2,0.62) {.32};
\node[font=\tiny, text=monogreen!75!black] at (axis cs:2,0.92) {.18};
\fill[oursblue] (axis cs:2.62,0) rectangle (axis cs:3.38,0.501);
\fill[oursblue!18] (axis cs:2.62,0.501) rectangle (axis cs:3.38,0.836);
\pgfplotsextra{\begin{scope}\clip (axis cs:2.62,0.501) rectangle (axis cs:3.38,0.836);
\path (axis cs:2.62,0.501) coordinate (h0);
\foreach \i in {-30,...,6} \draw[oursblue, line width=.5pt, shift={(h0)}] (\i*3.4pt,0) -- ++(4cm,4cm);
\end{scope}}
\draw[oursblue, line width=.4pt] (axis cs:2.62,0.836) -- (axis cs:3.38,0.836);
\node[font=\tiny, text=white] at (axis cs:3,0.22) {.50};
\node[font=\tiny, fill=oursblue, inner sep=1pt, text=white] at (axis cs:3,0.62) {.34};
\node[font=\tiny, text=oursblue!75!black] at (axis cs:3,0.92) {.16};
\fill[basegray] (axis cs:4.62,0) rectangle (axis cs:5.38,0.438);
\fill[basegray!18] (axis cs:4.62,0.438) rectangle (axis cs:5.38,0.780);
\pgfplotsextra{\begin{scope}\clip (axis cs:4.62,0.438) rectangle (axis cs:5.38,0.780);
\path (axis cs:4.62,0.438) coordinate (h0);
\foreach \i in {-30,...,6} \draw[basegray, line width=.5pt, shift={(h0)}] (\i*3.4pt,0) -- ++(4cm,4cm);
\end{scope}}
\draw[basegray, line width=.4pt] (axis cs:4.62,0.780) -- (axis cs:5.38,0.780);
\node[font=\tiny, text=white] at (axis cs:5,0.22) {.44};
\node[font=\tiny, fill=basegray, inner sep=1pt, text=white] at (axis cs:5,0.62) {.34};
\node[font=\tiny, text=black!65] at (axis cs:5,0.92) {.22};
\fill[monogreen] (axis cs:5.62,0) rectangle (axis cs:6.38,0.501);
\fill[monogreen!18] (axis cs:5.62,0.501) rectangle (axis cs:6.38,0.816);
\pgfplotsextra{\begin{scope}\clip (axis cs:5.62,0.501) rectangle (axis cs:6.38,0.816);
\path (axis cs:5.62,0.501) coordinate (h0);
\foreach \i in {-30,...,6} \draw[monogreen, line width=.5pt, shift={(h0)}] (\i*3.4pt,0) -- ++(4cm,4cm);
\end{scope}}
\draw[monogreen, line width=.4pt] (axis cs:5.62,0.816) -- (axis cs:6.38,0.816);
\node[font=\tiny, text=white] at (axis cs:6,0.22) {.50};
\node[font=\tiny, fill=monogreen, inner sep=1pt, text=white] at (axis cs:6,0.62) {.32};
\node[font=\tiny, text=monogreen!75!black] at (axis cs:6,0.92) {.18};
\fill[oursblue] (axis cs:6.62,0) rectangle (axis cs:7.38,0.487);
\fill[oursblue!18] (axis cs:6.62,0.487) rectangle (axis cs:7.38,0.840);
\pgfplotsextra{\begin{scope}\clip (axis cs:6.62,0.487) rectangle (axis cs:7.38,0.840);
\path (axis cs:6.62,0.487) coordinate (h0);
\foreach \i in {-30,...,6} \draw[oursblue, line width=.5pt, shift={(h0)}] (\i*3.4pt,0) -- ++(4cm,4cm);
\end{scope}}
\draw[oursblue, line width=.4pt] (axis cs:6.62,0.840) -- (axis cs:7.38,0.840);
\node[font=\tiny, text=white] at (axis cs:7,0.22) {.49};
\node[font=\tiny, fill=oursblue, inner sep=1pt, text=white] at (axis cs:7,0.62) {.35};
\node[font=\tiny, text=oursblue!75!black] at (axis cs:7,0.92) {.16};
\draw[basegray, line width=.4pt] (axis cs:0.62,0) -- (axis cs:0.62,1) -- (axis cs:1.38,1) -- (axis cs:1.38,0);
\draw[monogreen, line width=.4pt] (axis cs:1.62,0) -- (axis cs:1.62,1) -- (axis cs:2.38,1) -- (axis cs:2.38,0);
\draw[oursblue, line width=.4pt] (axis cs:2.62,0) -- (axis cs:2.62,1) -- (axis cs:3.38,1) -- (axis cs:3.38,0);
\draw[basegray, line width=.4pt] (axis cs:4.62,0) -- (axis cs:4.62,1) -- (axis cs:5.38,1) -- (axis cs:5.38,0);
\draw[monogreen, line width=.4pt] (axis cs:5.62,0) -- (axis cs:5.62,1) -- (axis cs:6.38,1) -- (axis cs:6.38,0);
\draw[oursblue, line width=.4pt] (axis cs:6.62,0) -- (axis cs:6.62,1) -- (axis cs:7.38,1) -- (axis cs:7.38,0);
\end{axis}
\node[anchor=south, font=\scriptsize] at ([yshift=0cm]current bounding box.north) {%
  \swatch{basegray}~No reranker\quad \swatch{monogreen}~monoT5\quad \swatch{oursblue}~GainRank\qquad
  \tikz[baseline=-.65ex]\fill[black!55] (0,-.08) rectangle (.28,.1);~visited\quad \tikz[baseline=-.65ex]{\fill[black!10] (0,-.08) rectangle (.28,.1); \begin{scope}\clip (0,-.08) rectangle (.28,.1); \foreach \i in {-3,...,3} \draw[black!55, line width=.5pt] (\i*3.4pt,-.08) -- ++(.3,.3); \end{scope} \draw[black!55, line width=.4pt] (0,-.08) rectangle (.28,.1);}~shown, not visited\quad \tikz[baseline=-.65ex]\draw[black!55, line width=.4pt] (0,-.08) rectangle (.28,.1);~never shown};
\end{tikzpicture}%
}
\caption{Search budget and evidence use with Tongyi, using ITER-4B and AgentIR-4B as first-stage retrievers. (a)~Gold coverage by turn $k$: the fraction of each question's gold documents that have appeared in a top-ten list within the first $k$ turns, averaged over the 830 questions. (b)~Official-judge accuracy when the agent must answer within 20, 30, 50, or 100 turns.
(c)~Fractions of each question's gold documents, for each retriever: shown in the top ten and visited, shown but never visited, and never shown, averaged over questions.}
\label{fig:budget-evidence}
\end{figure*}

\textbf{Unvisited documents rank ahead of visited ones.} Visited documents are fully covered by definition, so a marginal-gain reranker should rank them below unvisited ones. Within the top ten documents returned at each search, we calculate the percentage of visited--unvisited pairs in which the visited document ranks higher (\emph{Visited-ahead pairs} in Table~\ref{tab:behaviour}). Relevance rerankers have a gold-document Visited-ahead rate of 56.4--63.0\%, compared with 5.7\% for GainRank; for evidence documents, the rates are 55.4--61.5\% and 10.0\%.
Under GainRank, unvisited gold documents have a mean rank of 2.4, compared with 4.0 for visited ones (\emph{Rank of gold} in Table~\ref{tab:behaviour}).

This preference depends on both visit history and gain supervision. Removing either one raises the gold-document \emph{Visited-ahead} rate from 5.7\% to 62.9\% without visit history and 55.3\% with relevance-only training (w/o coverage).

\textbf{Gain training returns more new relevant documents.} A document counts as new if it did not appear in any earlier search result. Although GainRank and its relevance-trained variant (w/o coverage) return almost the same number of gold documents per search (0.854 vs.\ 0.851; \emph{Docs per search} in Table~\ref{tab:behaviour}), GainRank returns more new gold documents (0.173 vs.\ 0.153) and new evidence documents (0.315 vs.\ 0.295).

Together, these results show that GainRank ranks unvisited relevant documents ahead of visited ones and returns more new relevant documents, while returning as many gold documents as relevance-only training.

\subsection{Search Budget and Evidence Use}
\label{sec:budget-evidence}

How does GainRank's advantage change when the agent can search for only a limited number of turns? We evaluate Tongyi with ITER-4B and AgentIR-4B under budgets of 20, 30, 50, and 100 agent turns, prompting the agent to answer when the budget is reached. With these two retrievers, GainRank is less accurate than monoT5 when the agent can use all 100 turns.

\textbf{GainRank surfaces gold documents earlier.}
With both retrievers, the advantage over monoT5 is largest in early turns (Figure~\ref{fig:budget-evidence}(a)) and narrows as monoT5 retrieves more gold documents in later turns. GainRank stays above monoT5 at every turn.

\textbf{The accuracy advantage is largest under small budgets.} With a 20-turn budget, GainRank achieves the highest official-judge accuracy on both retrievers (Figure~\ref{fig:budget-evidence}(b)), exceeding no reranking by 9.2--9.5 percentage points and monoT5 by 0.6--2.9 points. As the budget increases, GainRank's advantage in gold coverage narrows, and its accuracy advantage narrows with it; monoT5 achieves higher accuracy from 30 turns with ITER-4B and at 100 turns with AgentIR-4B.

\textbf{More shown gold documents do not lead to more visits.} At the full budget, GainRank leaves fewer gold documents never shown than monoT5 with both retrievers (0.16 vs.\ 0.18), but the agent visits a similar fraction of gold documents with either reranker (0.49--0.50; Figure~\ref{fig:budget-evidence}(c)). The additional gold documents that GainRank surfaces therefore remain shown but unvisited (0.34 vs.\ 0.32 on ITER-4B and 0.35 vs.\ 0.32 on AgentIR-4B). Because the agent, not the reranker, decides which shown documents to visit, this choice may limit the accuracy gains from improved retrieval.

Overall, these results suggest that GainRank's main advantage is surfacing gold documents earlier, which matters most when the agent has few turns to search.

\section{Conclusion}
Reranking for deep-research agents benefits from accounting for information already covered by previously visited documents. We formulated this objective as marginal gain and first evaluated it through online LLM judging. We then used the selected judge's relevance and coverage labels to train a compact cross-encoder that scores candidates against the agent's visit history.

GainRank improves answer accuracy over no reranking and reduces agent steps on both BrowseComp-Plus and InfoSeek-Eval. Ablations on BrowseComp-Plus show that the visit history provides information beyond the main question and pre-search reasoning, and that gain training outperforms relevance-only training. Further analysis shows that the reranker ranks unvisited relevant documents ahead of visited ones, returns more new relevant documents, and surfaces gold documents earlier in the trajectory; its accuracy advantage is largest when the agent has few turns to search. These findings highlight the value of ranking documents by both their relevance to the main question and the additional information they provide beyond previously visited documents.

Future work could model marginal gain at a finer granularity, for example by splitting the main question into the aspects it asks about and judging which aspects each candidate newly addresses, as in aspect-based diversification~\cite{agrawal2009,santos2010xquad}. It could also account for redundancy among candidates shown together, for example by discounting a candidate whose useful facts are already contained in higher-ranked candidates from the same search.

\bibliography{iter}

\end{document}